%% file: cellscientist_main.tex
\ifdefined\pdfminorversion\pdfminorversion=7\fi
\documentclass[11pt]{article}

\usepackage{cellscientist_preprint}
\usepackage{fontawesome5}

\usepackage{amsmath,amsfonts,bm}

\title{Grounding Autonomous Scientific Discovery\\
in Biological Knowledge and Data}
\hypersetup{
  pdftitle={CellScientist: Grounding Autonomous Scientific Discovery in Biological Knowledge and Data},
  pdfauthor={Yuyang Sun, Tianjie Ju, Xiaotian Wang, Hao Fei},
  pdfsubject={Preprint},
  pdfkeywords={Autonomous AI, Scientific Discovery, Cellular Biology, Large Language Models, Agent Systems, Computational Biology}
}
\shorttitle{\csBrand}  %

\author[1]{Yuyang Sun}
\author[2,*]{Tianjie Ju}
\author[3]{Xiaotian Wang}
\author[4]{Hao Fei}

\affil[1]{University of Science and Technology of China}
\affil[2]{National University of Singapore}
\affil[3]{Institute of Automation, Chinese Academy of Sciences}
\affil[4]{University of Oxford}

\date{December 18, 2026}
\correspondence{frontsea040320@gmail.com}
\newcommand{\csSiteMark}{%
  \begin{tikzpicture}[x=1pt,y=1pt,baseline=1.9pt,draw=csViolet,line width=.73pt]
    \draw (5.1,5.1) circle (4.65pt);
    \draw (5.1,5.1) ellipse (2.04pt and 4.65pt);
    \draw (.5,5.1) -- (9.7,5.1);
  \end{tikzpicture}}
\newcommand{\csHubMark}{%
  \begin{tikzpicture}[x=1pt,y=1pt,baseline=2.35pt,rounded corners=.12pt]
    \filldraw[fill=yellow!68!orange,draw=orange!78!black,line width=.42pt] (6,5.9) circle (4.94pt);
    \foreach \x in {4.2,7.8}{
      \fill[csInk] (\x,7.2) circle (.54pt);
      \fill[orange!44!red!65] (\x,5.93) ellipse (.71pt and .38pt);}
    \fill[csInk] (4.65,5.64) .. controls (5.34,5.16) and (6.66,5.16) .. (7.35,5.64)
      .. controls (7.18,3.48) and (4.82,3.48) .. cycle;
    \foreach \d in {-1,1}{
      \begin{scope}[shift={(6,0)},xscale=\d]
        \filldraw[fill=yellow!68!orange,draw=orange!75!black,line width=.41pt,line join=round]
          (1.02,.48) .. controls (.55,1.52) and (.6,2.85) .. (1.28,3.15)
          .. controls (1.7,3.28) and (1.76,2.82) .. (1.9,2.36)
          -- (3.46,4.43) .. controls (3.84,4.84) and (4.32,4.47) .. (4.14,4.07)
          -- (3.56,3.09) -- (5.09,4.12) .. controls (5.68,4.42) and (5.84,3.77) .. (5.52,3.53)
          -- (4.27,2.54) -- (5.52,2.91) .. controls (6.07,3.09) and (6.13,2.46) .. (5.83,2.26)
          -- (4.52,1.6) -- (5.3,1.62) .. controls (5.81,1.55) and (5.68,1.04) .. (5.28,.89)
          .. controls (3.8,.18) and (2.06,-.02) .. cycle;
      \end{scope}}
  \end{tikzpicture}}
\newcommand{\csSiteURL}{https://cellscientist.github.io/}
\newcommand{\csCodeURL}{https://github.com/CellScientist/CellScientist}
\newcommand{\csOrgURL}{https://huggingface.co/CellScientist}
\newcommand{\csGitMark}{\raisebox{-.12em}{\textcolor{csInk}{\faGithub}}}
\newcommand{\csResource}[3]{%
  \href{#2}{\mbox{#1\hspace{3.5pt}#3}}}
\newcommand{\csResourceSep}{%
  \hspace{10pt}\textcolor{csRule}{\rule[-1.4pt]{.55pt}{9pt}}\hspace{10pt}}
\newcommand{\csProjectLinks}{%
  \fontsize{10}{12}\selectfont
  \csResource{\csSiteMark}{\csSiteURL}{\csSiteURL}\\[3pt]
  \csResource{\csGitMark}{\csCodeURL}{https://github.com/CellScientist}\csResourceSep
  \csResource{\csHubMark}{\csOrgURL}{\csOrgURL}}

\newcommand{\modelname}{\mbox{CellScientist}\xspace}

\begin{document}

\maketitle
\thispagestyle{plain}

\begin{abstract}
In single-cell and spatial omics, changes in cell composition can obscure shifts in gene expression within cell types. Distinguishing these effects requires comparisons that the available data and sampling design can support. We introduce \modelname, an autonomous research agent that combines two mechanisms. Scientific Semantic Alignment checks whether the data, unit of inference, statistical estimand, and analysis plan match the research question. Comprehensive Biological Prior Injection draws on ontologies, established workflows, retrieved literature, and tool constraints to guide hypothesis generation and study design. Given a topic brief and a dataset, \modelname{} formulates hypotheses, runs analyses with resampling and sensitivity checks, and links manuscript claims to recorded results. A single automated reviewer blinded to system identity rated 300 manuscripts across 20 topics on seven dimensions. For manuscripts generated with the same GPT backbone, \modelname{} had a higher mean composite score than OpenScientist on 19 of 20 topics. The mean difference across topics was 0.81 points on a 1--10 scale. The largest differences favored \modelname{} in data--conclusion traceability (7.75 vs.\ 5.73) and reproducibility (6.05 vs.\ 4.42).
\end{abstract}

\keywords{Autonomous AI\kwsep Scientific Discovery\kwsep Cellular Biology\\
Large Language Models\kwsep Agent Systems\kwsep Computational Biology}
\clearpage

\input{sections/intro.tex}
\clearpage
\input{sections/method.tex}

\input{sections/experiments.tex}
\Needspace{.26\textheight}
\input{sections/related_works.tex}
\input{sections/conclusion.tex}

\clearpage
\bibliography{references}
\bibliographystyle{plainnat}

\clearpage
\input{appendix/appendix.tex}

\end{document}

%% file: sections/intro.tex
\begin{figure}[!t]
\centering
\includegraphics[trim=8.5bp 0bp 8.5bp 0bp,clip,width=\linewidth]{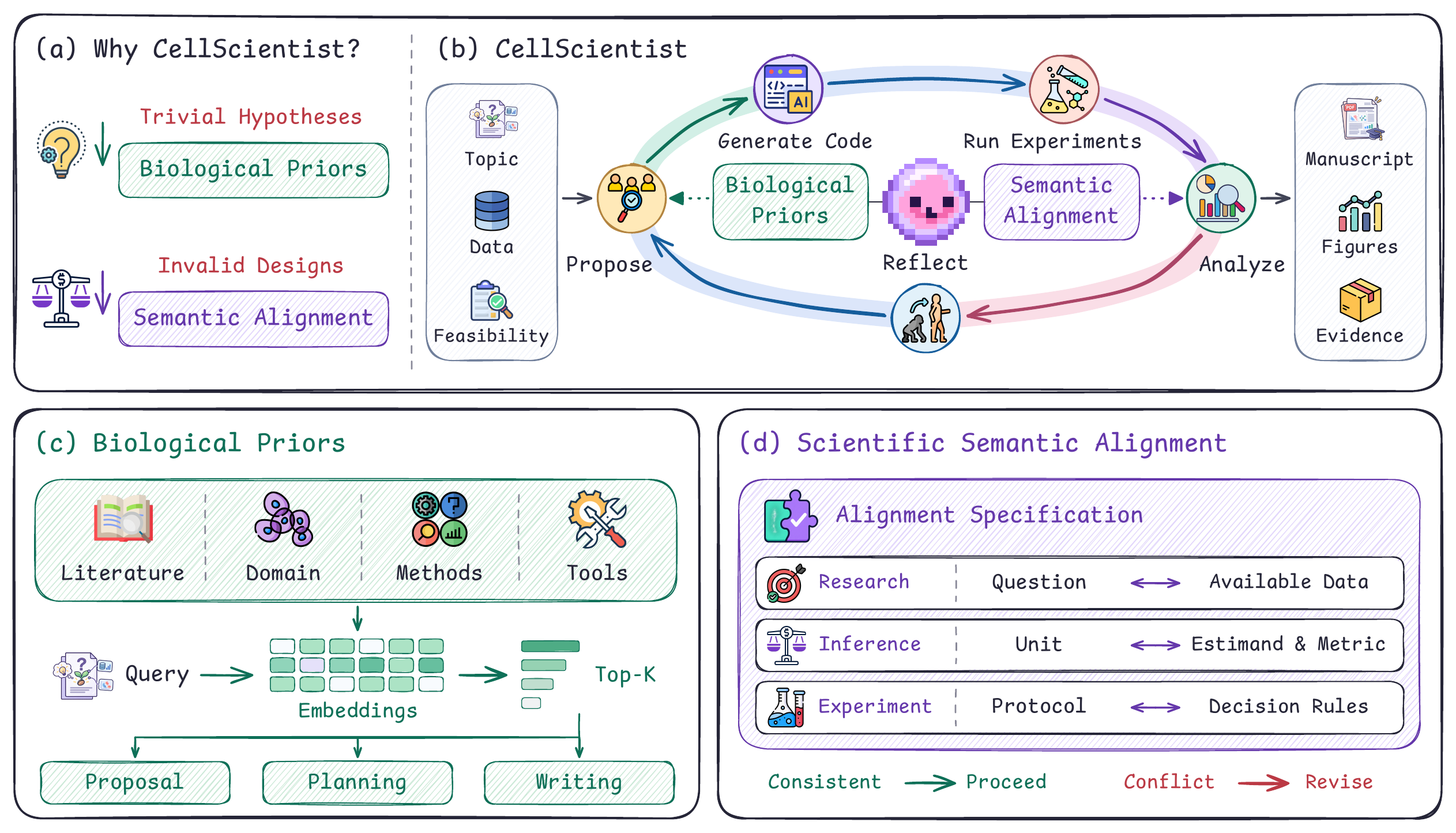}
\caption{\textbf{How CellScientist guides and checks a study.} (a--b) Biological priors help the agent choose relevant questions. Semantic checks flag infeasible designs as the agent iterates from a topic to a report. (c) The agent ranks knowledge entries by cosine similarity and retrieves the top $K$ per source type for proposals, planning, and writing. (d) Before execution, the agent checks that the data support the question, the metric matches the estimand and unit, and the protocol implements the decision rules.}
\label{fig:framework}
\label{fig:overview}
\end{figure}

\section{Introduction}

The rapid advancement of large language models (LLMs) in recent years has inspired researchers worldwide to envision the transformative potential of AI-augmented scientific discovery~\citep{zhang2024scientificllmsurvey}. From accelerating hypothesis generation to automating data analysis, AI systems are increasingly demonstrating their capacity to enhance human scientific inquiry. This progress has emboldened a growing community to pursue an even more ambitious goal: enabling AI to conduct research autonomously, mirroring the creativity and rigor of human scientists.

Early explorations into autonomous AI-driven research have yielded promising results across diverse domains. \textit{AlphaEvolve}~\citep{novikov2025alphaevolve} leveraged LLMs as operators within evolutionary algorithms, successfully discovering novel heuristic optimization strategies that outperform hand-designed methods. \textit{AlphaFold}~\citep{jumper2021highly} revolutionized structural biology by predicting protein structures with unprecedented accuracy, demonstrating AI's capacity to solve long-standing scientific challenges. Similarly, \textit{FunSearch}~\citep{romera2024mathematical} employed LLMs to discover new mathematical constructs and combinatorial algorithms, expanding the frontiers of computational mathematics. These pioneering works collectively illustrate AI's potential to explore uncharted territories in science.

These systems excel in well-defined, computation-intensive tasks such as structure prediction and algorithm optimization, where the problem formulation and objective are specified in advance. Extending AI assistance across the broader research workflow—from formulating a question on a given dataset to designing analyses, running checks, and reporting findings—introduces a different set of challenges. In particular, we study how research agents align biological questions with the available samples, inferential units, and statistical estimands.

The recent introduction of the \textit{AI Scientist} framework~\citep{lu2026towards} marks a paradigm shift in this landscape. AI Scientist pioneers a fully autonomous research pipeline capable of transforming a nascent idea into a complete scientific manuscript—encompassing hypothesis formulation, experimental design, execution, and manuscript generation. This comprehensive autonomy represents a significant leap forward, opening the door to scalable, end-to-end AI-driven research. Yet, this advancement also raises a natural and pressing question: \textbf{Can such an autonomous AI scientist conduct rigorous, impactful research in mature, knowledge-intensive scientific domains?}

This question is particularly salient in fields like cellular biology, a cornerstone of modern AI for science (AI4Science) research, where foundation models and LLM-derived representations are increasingly being developed for cellular data analysis~\citep{theodoris2023geneformer,cui2024scgpt,cui2025towards,baek2025single,chen2025simple}. Cellular biology is characterized by intricate, multi-scale phenomena governed by complex regulatory networks, stochastic processes, and context-dependent mechanisms. Conducting meaningful research in this domain demands not only technical proficiency but also deep domain expertise, rigorous adherence to experimental constraints, and the ability to generate biologically interpretable insights---capabilities that remain challenging for current general-purpose LLMs~\citep{zhang2026cellverse}. As illustrated in Figure~\ref{fig:overview}a, an autonomous AI scientist operating in such a domain must address two fundamental challenges:

\textbf{(1) Can an autonomous AI scientist formulate scientifically valuable research questions?} Research questions define the trajectory and impact of scientific inquiry. In mature fields, trivial or poorly motivated questions lead to incremental findings with limited novelty or relevance. An autonomous system must possess the contextual awareness and domain grounding necessary to identify open problems that are both feasible and scientifically significant.

\textbf{(2) Can such a system conduct methodologically sound research processes?} Mismatched inferential units, unadjusted confounders, and improper controls can render findings spurious or irreproducible. An autonomous research agent needs structured checks throughout the workflow—from hypothesis specification to evidence synthesis—so that analytical choices, controls, and reported claims remain consistent with the observed data and domain conventions.

These requirements are complementary: domain knowledge guides question selection and modeling choices, whereas semantic alignment checks whether estimands, controls, and evidence support the intended claims.

To address these challenges, we introduce \modelname, an autonomous agent framework designed for structured, evidence-grounded computational research in cellular biology. \modelname{} combines two core mechanisms in a \textbf{dual-grounding paradigm}:
\begin{itemize}[noitemsep, topsep=1pt, leftmargin=*]
    \item \textbf{Scientific Semantic Alignment}: A structured contract and review mechanism that checks consistency among research questions, data feasibility, inferential units, statistical estimands, and analysis plans. Before full execution, it validates schema and data-derived constraints and flags concrete analytical mismatches.

    \item \textbf{Comprehensive Biological Prior Injection}: A retrieval-based prior system that supplies domain knowledge at multiple decision points. By integrating structured ontologies, canonical workflows, automated literature retrieval, and tool execution constraints, \modelname{} guides search toward biologically motivated hypotheses and domain-appropriate analytical protocols.
\end{itemize}

Guided by this dual-grounding paradigm, \modelname{} formulates research questions from topic briefs and datasets, designs and executes multi-stage analyses with resampling, falsification, and sensitivity checks, and compiles evidence-grounded manuscripts. In the scored sample, \modelname{} received higher mean composite ratings than the baselines. With the same GPT backbone, the largest differences relative to OpenScientist were in traceability and reproducibility. Both ablated variants scored below the full system in a separate comparison.

%% file: sections/method.tex
\section{Method}
\label{sec:method}

\subsection{Overview}
\label{sec:method_overview}

\modelname{} addresses autonomous computational research through a dual-grounding paradigm: (1) \textbf{Scientific Semantic Alignment}, which checks consistency among research objectives, data feasibility, inferential units, and analysis designs, thereby screening out internally inconsistent or infeasible proposals, and (2) \textbf{Comprehensive Biological Prior Injection}, which integrates domain ontologies, canonical workflows, literature evidence, and tool execution constraints to guide biologically informed exploration within a narrowed search space.

Figure~\ref{fig:framework} illustrates these complementary mechanisms. Given a research topic, the system establishes feasibility constraints from available data, generates proposals grounded in retrieved priors, validates them against alignment criteria, and iteratively refines experiments through best-first search with scientific reflection. This interaction allows prior knowledge to guide exploration while alignment constraints continuously screen the resulting research decisions. Evidence packages are assembled with explicit traceability to experimental artifacts for manuscript generation (Figure~\ref{fig:pipeline}).

\subsection{Scientific Semantic Alignment}
\label{sec:alignment}

Scientific semantic alignment is designed to keep generated research workflows internally consistent and compatible with the observed data. \modelname{} checks explicit alignment among the research question, experimental protocol, primary estimand, and decision criteria.

Before generating proposals, the system compiles a feasibility report $\mathcal{F}_0$ by inspecting data sources—recording schema information, missing patterns, and metadata constraints without loading full datasets. Each research proposal is then formalized as an alignment specification:
\begin{equation}
    \mathcal{A} = (Q, H, U, P, G, \theta, \mu, \delta, V, F),
\end{equation}
where $Q$ is the research question, $H$ the hypothesis, $U$ the inference unit, $P$ the target population, $G$ the comparison groups, $\theta$ the primary estimand, $\mu$ the primary metric with explicit formula, $\delta$ the decision rules, $V$ the validation strategy, and $F$ the mandatory falsification tests.

This specification checks alignment across three levels: \textit{research alignment} verifies question--data compatibility; \textit{inference alignment} checks consistency among variable definitions, inferential units, and estimands; and \textit{experimental alignment} checks whether protocols support the prespecified evidence requirements. The compiler validates required fields and data-derived execution constraints, while a separate semantic review flags concrete inconsistencies among the question, inferential unit, estimand, and analysis plan before full execution (Appendix~\ref{app:contract}).

\subsection{Comprehensive Biological Prior Injection}
\label{sec:priors}

\begin{figure}[t]
\centering
\includegraphics[trim=8.5bp 0bp 8.5bp 0bp,clip,width=\linewidth]{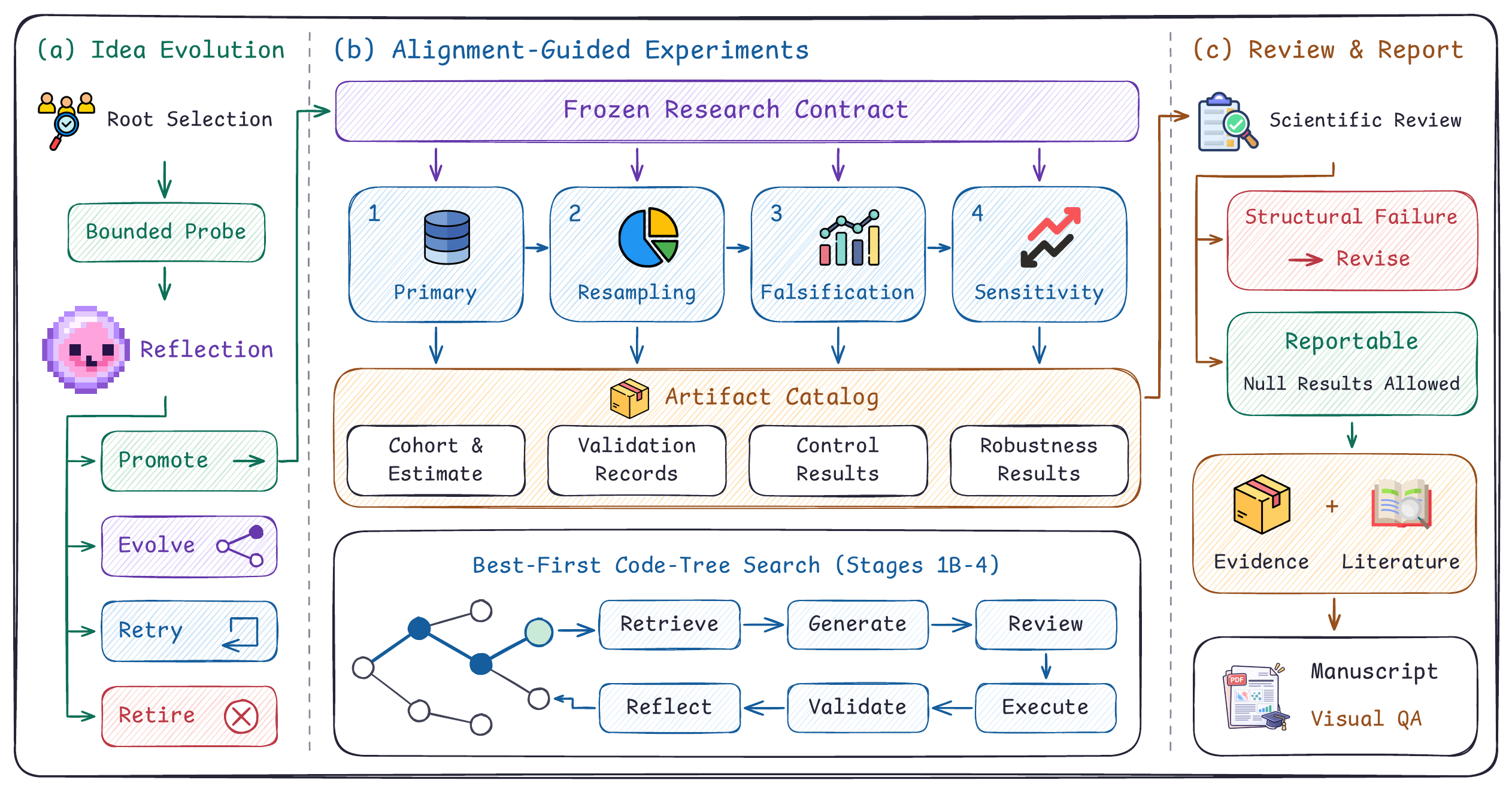}
\caption{\textbf{From candidate selection to reporting.} (a) The agent uses probes to assess feasibility and excludes preliminary effect sizes and $p$-values from candidate ranking. Evolution changes the idea. A retry keeps its definitions fixed. (b) Data preparation (1A) precedes primary analysis (1B). Best-first search includes independent code review and isolated execution. Later stages use frozen artifacts for resampling at the inference unit, falsification tests, and sensitivity analyses. (c) Structural failures trigger revision. Null and inconclusive results remain reportable with limitations.}
\label{fig:pipeline}
\end{figure}

Biological priors guide the system toward biologically motivated questions and domain-appropriate analysis designs. \modelname{} integrates four complementary knowledge sources: domain priors encoding common pitfalls, canonical methods covering standard workflows, literature evidence from high-impact publications, and tool execution proficiencies documenting adapter interfaces and parameter constraints. Its literature grounding builds on retrieval-augmented scientific assistants that connect generated answers to primary sources~\citep{lala2023paperqa}.

\Needspace{6\baselineskip}
All knowledge sources are normalized into a unified representation
\begin{equation}
\mathcal{K}_i = (\text{id}, \tau, \text{tier}, \text{title}, \text{summary}, \mathbf{k}, \mathbf{f}, s, m),
\end{equation}
where $\tau$ indicates the knowledge type and tier encodes priority. Following the retrieval-augmented generation paradigm~\citep{lewis2020rag}, relevant priors for a research proposal text $q$ are retrieved through semantic embedding:
\begin{equation}
    \mathcal{K}_t = \text{TopK}\left(\text{Rank}_{\text{cosine}}\left(\phi(q), \{\phi(e) : e \in \mathcal{K}\}\right)\right),
\end{equation}
where $\phi(\cdot)$ is a local sentence transformer (bge-m3) mapping text to normalized vectors. Retrieval computes cosine similarities between query and pre-computed entry embeddings, selecting top-K entries per knowledge type with tier and facet filtering.

Retrieved priors are injected at multiple decision points: during proposal generation to establish search context, during experiment planning to constrain parameter configurations, and during manuscript writing to provide citation context.

\subsection{Best-First Experiment Search with Reflection}
\label{sec:search}

The discovery engine combines best-first tree search with scientific reflection to iteratively refine experimental implementations while maintaining semantic alignment. This design builds on language-agent paradigms that interleave reasoning and action, search over deliberate reasoning paths, and improve through verbal self-feedback~\citep{yao2023react,yao2023tot,shinn2023reflexion,madaan2023selfrefine}. Each experiment node $v_i = (p_i, c_i, e_i, \phi_i, F_i, r_i)$ contains the analysis plan, executable code, execution trace, implementation utility, output artifacts, and structured reflection.

Figure~\ref{fig:pipeline} illustrates the workflow. The search operates through four analysis stages: Stage 1 constructs the analysis cohort and computes the primary estimand; Stage 2 executes resampling validation; Stage 3 performs falsification tests; Stage 4 conducts sensitivity analyses. Each stage has an artifact contract, and downstream stages access frozen upstream results through a run-scoped catalog.

After execution, each node undergoes structured reflection $r_i = \text{Reflect}(p_i, c_i, e_i, F_i,\allowbreak \mathcal{A},\allowbreak \mathcal{R}_{i-1})$ examining: (1) data-design concerns including label leakage and shortcuts; (2) metric semantics; (3) statistical validity; and (4) falsification adequacy. Reflections generate scientific interpretations (propagated as compressed context) and blocking anomalies (tracked via obligation ledger).

A two-tier memory system maintains context efficiency: short-term memory retains complete information from the most recent node, while long-term memory incrementally compresses earlier nodes into a fixed-budget summary. The reflection mechanism uses records of failed strategies to guide pruning, steering subsequent search steps away from previously identified pitfalls.

\subsection{Evidence Compilation and Manuscript Generation}
\label{sec:manuscript}

Manuscript generation is enabled when all four analysis stages complete successfully or a prespecified terminal outcome is documented. The evidence package contains: the alignment specification $\mathcal{A}$, data preparation audit from $\mathcal{F}_0$, stage execution records with artifact inventories, the obligation ledger, deterministic figure scripts, and recomputation entry points. This package, together with retrieved literature citations, supports evidence-grounded authoring where claims link directly to recorded experimental outputs. The final archive retains the idea lineage, tool invocations, code executions with artifacts, environment metadata, and terminal outcome to support post-hoc inspection, auditing, and reanalysis.

%% file: sections/experiments.tex
\section{Experiments}
\label{sec:experiments}

\subsection{Experimental Setup}

\textbf{Task and Data.} We evaluate end-to-end research generation on 20 single-cell and spatial omics topics spanning lung repair, cancer immunology, and immune-cell dynamics, each paired with real-world data. Appendix~\ref{app:datasets} reports the complete dataset registry, provenance, runtime objects, and inferential units. Given a topic brief and its associated dataset, each system formulates a hypothesis, selects an inferential design and statistical estimand, executes the analysis, generates figures, and writes a manuscript.

\textbf{Systems.} We evaluate \modelname{} with Gemini 3.8 Flash and GPT-5.6 Sol. The baselines are OpenScientist~\citep{roberts2026openscientist} with GPT-5.6 Sol and AI Scientist v1~\citep{lu2026towards} with each backbone. For each of the 20 topics, we evaluate three runs per configuration, with one manuscript from each run. This yields 60 manuscripts per configuration and 300 in total.

\textbf{Evaluation.} A single automated reviewer (Claude Opus 5), blinded to system identity, scores each manuscript PDF on seven dimensions from 1 to 10: Novelty, Soundness, Clarity, Significance, Reproducibility, Research Design Coherence, and Data--Conclusion Traceability. The composite score is their unweighted mean. This evaluation is separate from internal drafting review. Appendix~\ref{app:protocol} describes the scoring protocol and Appendix~\ref{app:topics} lists the topics.

\subsection{Comparative Results}

\begin{table}[t]
\centering
\caption{\textbf{Comparative results.} Scores for 60 manuscripts per configuration. Std gives the standard deviation of composite scores. Bold and underline mark the highest and second-highest means.}
\label{tab:comparative_results}
\footnotesize
\setlength{\tabcolsep}{3.8pt}
\begin{tabular*}{\linewidth}{@{\extracolsep{\fill}}l*{9}{c}@{}}
\toprule
\textbf{System} & \textbf{Nov.} & \textbf{Snd.} & \textbf{Clar.} & \textbf{Sig.} & \textbf{Rep.} & \textbf{Des.} & \textbf{Tra.} & \textbf{Comp.} & \textbf{Std} \\
\midrule
AI Scientist-Gemini & 4.13 & 4.17 & 6.68 & 3.93 & 5.13 & 4.95 & 4.97 & 4.85 & 1.05 \\
AI Scientist-GPT & 3.58 & 5.13 & 6.12 & 3.10 & 5.15 & 5.77 & 4.23 & 4.73 & 1.18 \\
OpenScientist & 4.13 & 5.67 & 6.82 & \underline{4.80} & 4.42 & 6.40 & 5.73 & 5.42 & 0.81 \\
\midrule
CellScientist-GPT & \underline{4.27} & \textbf{6.35} & \textbf{7.87} & 3.87 & \underline{6.05} & \textbf{7.52} & \textbf{7.75} & \underline{6.24} & 0.89 \\
CellScientist-Gemini & \textbf{5.27} & \underline{6.13} & \underline{7.70} & \textbf{5.28} & \textbf{6.72} & \underline{7.03} & \underline{7.13} & \textbf{6.47} & 1.20 \\
\bottomrule
\end{tabular*}
\end{table}

\textbf{Overall Performance.} In the evaluated sample, mean composite scores were 6.47 for \modelname{}-Gemini, 6.24 for \modelname{}-GPT, 5.42 for OpenScientist and 4.73--4.85 for AI Scientist v1 (Table~\ref{tab:comparative_results}). Table~\ref{tab:topic_level_uncertainty} reports paired differences calculated before rounding. With the same GPT backbone, \modelname{} had a higher mean score than OpenScientist on 19 of 20 topics. The mean paired difference was $+0.81$ points (95\% CI $[0.45, 1.11]$, $p_{\mathrm{perm}}=0.0004$). The cross-backbone comparison of \modelname{}-Gemini with OpenScientist gave $+1.04$ points (95\% CI $[0.50, 1.53]$, 15 wins, one tie and four losses, $p_{\mathrm{perm}}=0.0017$). Against AI Scientist v1 with the corresponding backbone, the mean differences were $+1.61$ for Gemini and $+1.51$ for GPT (19 of 20 topics each, both $p_{\mathrm{perm}}<0.0001$).

\textbf{Dimension-Level Patterns.} With GPT, the largest differences between \modelname{} and OpenScientist were in Data--Conclusion Traceability (7.75 vs.\ 5.73) and Reproducibility (6.05 vs.\ 4.42). The direction reversed for Significance (3.87 vs.\ 4.80). Among the five configurations, \modelname{}-GPT had the highest mean scores for Soundness (6.35), Clarity (7.87), Research Design Coherence (7.52) and Traceability (7.75). \modelname{}-Gemini had the highest means for Novelty (5.27), Significance (5.28) and Reproducibility (6.72).

\subsection{Visual Analysis}

\begin{figure}[t]
\centering
\includegraphics[width=\linewidth]{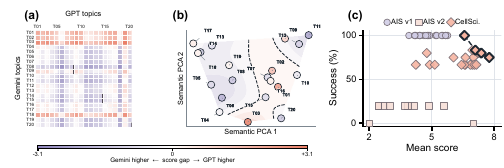}
\caption{\textbf{Backbone variation and the quality--reliability trade-off.} (a) GPT-minus-Gemini 3-paper mean score gaps across topics; diagonal cells compare matched topics. (b) Matched-topic gaps projected by principal component analysis (PCA) of topic embeddings; the dashed curve marks zero interpolated gap. (c) Reported mean score versus success rate per attempt. Bold markers denote the Pareto frontier.}
\label{fig:semantic_pareto}
\end{figure}

\textbf{Backbone Scores by Topic.} On the matched-topic diagonal of Figure~\ref{fig:semantic_pareto}a, Gemini scored higher on 12 topics and GPT on eight. The mean Gemini-minus-GPT difference was $+0.23$ points. Its 95\% confidence interval included zero ($[-0.32, 0.74]$, $p_{\mathrm{perm}}=0.418$). Figure~\ref{fig:semantic_pareto}a plots GPT minus Gemini.

\textbf{Semantic Clustering.} Figure~\ref{fig:semantic_pareto}b maps score gaps onto a PCA projection of topic descriptions embedded without scores. In the original 1024-dimensional space, neither neighborhood agreement on the preferred backbone ($p = 0.275$) nor Moran's $I$ for the score gap ($p = 0.291$) detected clustering.

\textbf{Quality and Reliability.} Figure~\ref{fig:semantic_pareto}c plots mean manuscript scores against reported success rates. All four points on the displayed Pareto frontier belong to \modelname{}: T17 (6.57, 100\%), T20 (7.10, 83.3\%), T11 (7.38, 80.0\%) and T08 (7.76, 75.0\%). AI Scientist v2 has scores for 12 of 20 topics and a mean success rate of 10.4\% across topics. Figure~\ref{fig:semantic_pareto}c shows scores even at 0\% success.

\clearpage
\subsection{Case Study}

\begin{figure}[H]
\centering
\captionsetup{position=bottom,skip=6pt}
\begin{csSourceFigure}{Selected panels from the original case studies}
\csSourceRow{a}{\includegraphics[width=\linewidth,trim=0pt 439pt 0pt 0pt,clip]{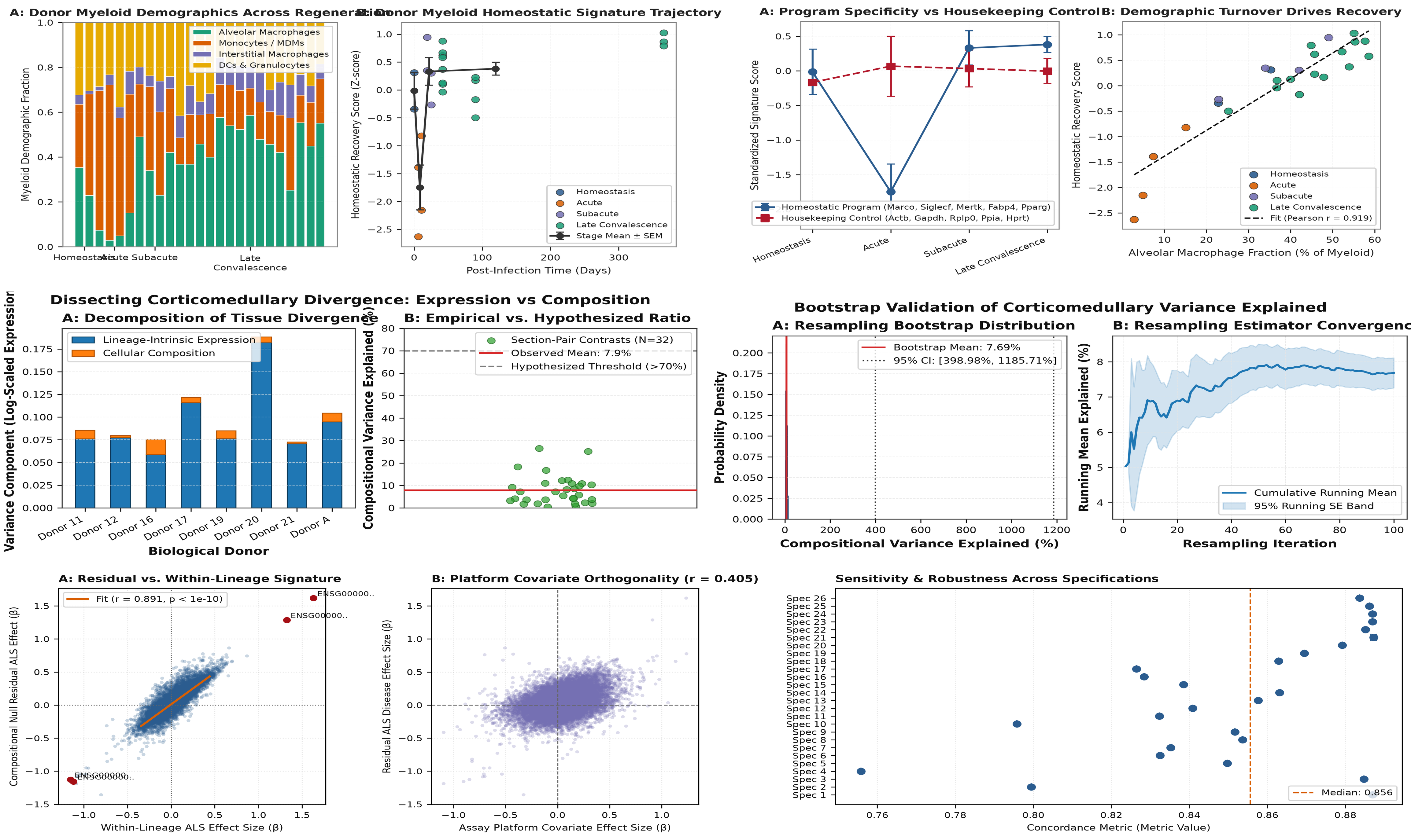}}
\csSourceRow{b}{%
  \includegraphics[height=0.199\linewidth]{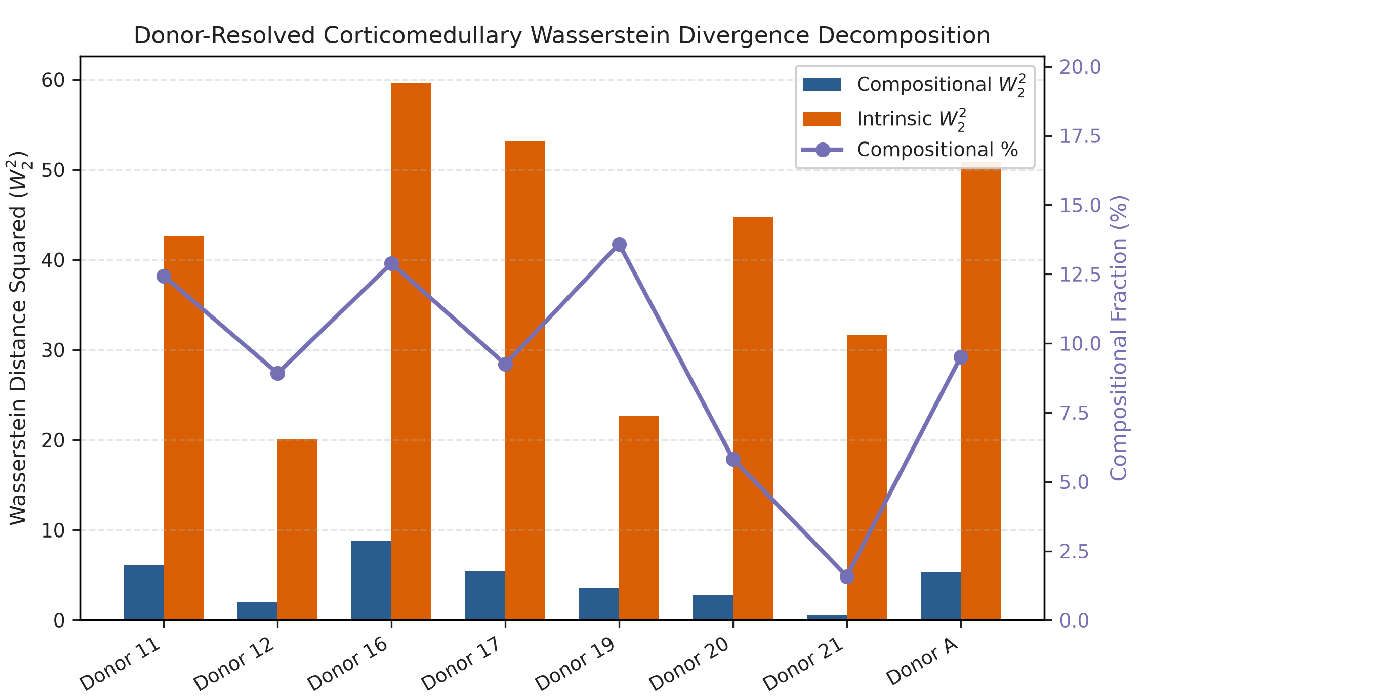}%
  \includegraphics[height=0.199\linewidth]{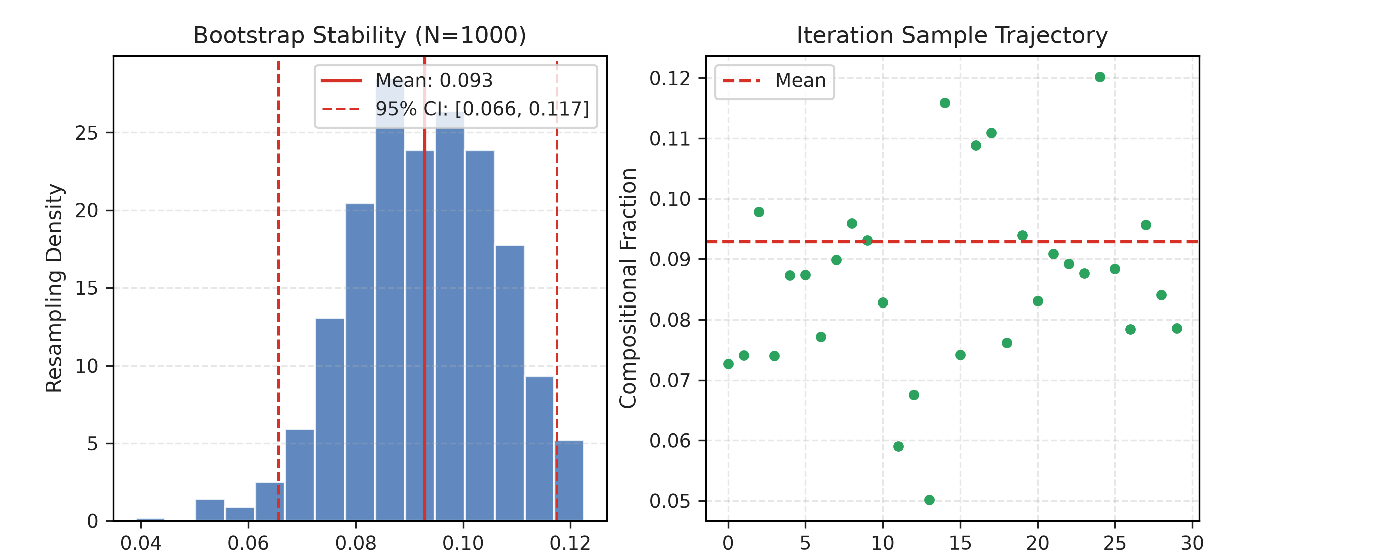}}
\csSourceRow{c}{\includegraphics[width=\linewidth,trim=0pt 0pt 0pt 443pt,clip]{figures/fig_case_study_combined.png}}
\end{csSourceFigure}
\caption{\textbf{Excerpts from the generated manuscripts.} (a) Composition-conditioned variance analysis in post-influenza lung. (b) Optimal transport decomposition of cortex--medulla divergence in human kidney. (c) Concordance between tissue-level residuals and within-population changes in ALS spinal cord.}
\label{fig:case_study}
\end{figure}

Figure~\ref{fig:case_study} shows how the choice of comparison shapes the interpretation of results in Gemini-generated manuscripts on lung recovery, kidney zonation and spinal cord disease. We selected these cases to illustrate the unit of inference, the estimand and the checks on each result. Appendix~\ref{app:casestudy} gives the detailed analyses and Appendix~\ref{app:original_casestudies} reproduces the original manuscripts.

\textbf{Post-influenza Lung.} A tissue can appear to recover if the proportions of its cell populations change. The lung study asks whether the association between post-infection stage and a homeostatic expression score persists after accounting for myeloid composition. The association weakens after adjustment.

\textbf{Renal Cortex and Medulla.} The kidney study compares regions within donors to distinguish variation in cell composition from expression differences within lineages. The transport model attributes most of the regional divergence to the within-lineage component.

\textbf{ALS Spinal Cord.} Using profiles from the same donors, the spinal cord study compares disease-associated expression differences after adjustment for cell composition with estimates obtained within lineages. The two estimates track one another across genes.

\clearpage
\subsection{Ablation Study}

\begin{figure}[htbp]
\centering
\includegraphics[width=\linewidth]{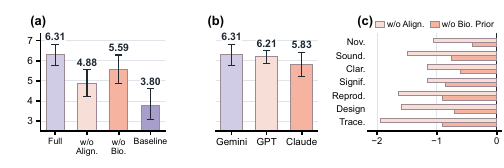}
\caption{\textbf{Ablation study.} (a) Component ablations and the AI Scientist v2 baseline. (b) Backbone comparison. (c) Per-dimension effects of removing semantic alignment or biological priors.}
\label{fig:ablation}
\end{figure}

\textbf{Component Effects.} In the separate ablation study (Figure~\ref{fig:ablation}a), mean composite scores were 6.31 for the full system, 4.88 without semantic alignment and 5.59 without biological priors. AI Scientist v2~\citep{yamada2025ai} averaged 3.80 over the 12 completed runs out of 100 attempts.

\textbf{Dimension Scores.} Removing alignment was associated with the largest decreases in Traceability ($-1.95$), Reproducibility ($-1.65$) and Design Coherence ($-1.60$). Without biological priors, the largest differences were in Reproducibility and Traceability (both $-0.90$), followed by Significance ($-0.85$) and Soundness ($-0.75$).

\textbf{Backbone Sensitivity.} In Figure~\ref{fig:ablation}b, the mean composite scores were 6.31 with Gemini, 6.21 with GPT and 5.83 with Claude.

\Needspace{.46\textheight}
\subsection{Failure Analysis}

\begin{figure}[H]
\begin{minipage}[t]{0.46\linewidth}
\vspace{0pt}
\centering
\includegraphics[width=\linewidth]{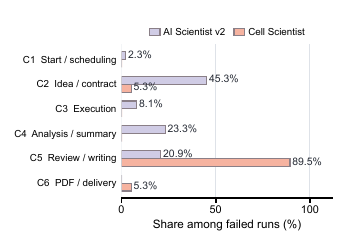}
\caption{\textbf{First blocking failure by stage.} Shares of failed Gemini runs within each system. Rounding can affect totals.}
\label{fig:failure_comparison}
\end{minipage}\hfill
\begin{minipage}[t]{0.50\linewidth}
\vspace{0pt}
\textbf{First Recorded Failure by Stage.} Figure~\ref{fig:failure_comparison} summarizes the stage at which the first blocking failure is recorded among failed Gemini runs. For AI Scientist v2, first recorded failures occur most often during idea and research-contract formation (C2; 45.3\%), followed by analysis and summary (C4; 23.3\%) and review and writing (C5; 20.9\%). For \modelname{}, no first blocking failures are recorded in C1, C3, or C4; 89.5\% occur during review and writing (C5), and 5.3\% each occur in C2 and C6. In the logged \modelname{} C5 failures, the blocking errors occur during figure rendering and LaTeX compilation.
\end{minipage}
\end{figure}

%% file: sections/related_works.tex
\section{Related Work}

Early AI-driven scientific discovery focused on solving specific computational problems within well-defined domains. \textit{AlphaFold}~\citep{jumper2021highly} revolutionized protein structure prediction through deep learning on structural databases, with accessible implementations such as ColabFold further streamlining structure-prediction workflows~\citep{kim2025easy}. \textit{FunSearch}~\citep{romera2024mathematical} discovered novel mathematical constructs by leveraging LLMs for combinatorial search, while a growing line of work has used LLM-guided evolutionary search to design and refine heuristic algorithms~\citep{liu2024evolution,yao2025multi,ye2024reevo}. \textit{AlphaEvolve}~\citep{novikov2025alphaevolve} scaled this paradigm to scientific and algorithmic discovery, and \textit{GNoME}~\citep{merchant2023scaling} accelerated materials discovery by predicting stable crystal structures. In chemistry, Coscientist automated experimental planning and execution, while ChemCrow augmented LLMs with expert chemical tools~\citep{boiko2023coscientist,bran2024chemcrow}. Together, these systems demonstrate AI's capacity to advance scientific frontiers, but their scope remains centered on particular domains or task families rather than the complete, general scientific lifecycle.

A fundamentally different paradigm emerged with the \textit{AI Scientist} framework~\citep{lu2026towards}, which pioneered fully autonomous, end-to-end research workflows—from idea generation through experimental execution to manuscript drafting. Its successor, AI Scientist v2, introduced agentic tree search to extend automated discovery to broader computational settings~\citep{yamada2025ai}, while OpenScientist explored an open agentic co-scientist for biomedical discovery~\citep{roberts2026openscientist}. More recently, Robin demonstrated multi-agent automation of scientific discovery across hypothesis generation, experimentation, and validation~\citep{ghareeb2026robin}. Applying end-to-end research agents to single-cell and spatial omics poses distinct methodological demands: analyses must respect nested biological sampling units, separate compositional shifts from within-population changes, and maintain consistency between statistical estimands and reported claims. \modelname{} targets these requirements by combining scientific semantic alignment with structured biological prior injection.

Complementary work has strengthened scientific language processing and evidence grounding. Domain-pretrained models such as SciBERT improve representations of scientific text~\citep{beltagy2019scibert}, while retrieval-augmented agents such as PaperQA ground scientific question answering in the literature~\citep{lala2023paperqa}. These advances provide important components for literature-aware agents, but do not by themselves enforce consistency among biological hypotheses, executable analyses, statistical estimands, and final claims.

%% file: sections/conclusion.tex
\section{Conclusion}

We present \modelname, an autonomous agent framework that combines Scientific Semantic Alignment with Comprehensive Biological Prior Injection to keep research questions, analyses, and claims consistent while guiding search toward biologically motivated questions. In the scored sample, \modelname{}-GPT had a higher mean composite score than OpenScientist on 19 of 20 topics, with a mean paired difference of $+0.81$ points. The largest differences were in data--conclusion traceability and reproducibility. The same reviewer assigned \modelname{}-GPT a lower mean score for significance. The case studies illustrate how the framework links biological questions to donor-level analyses, controls, and sensitivity checks.

We evaluated \modelname{} on existing single-cell and spatial datasets using a single automated reviewer. Future work could compare these ratings with independent expert assessments and test the generated hypotheses experimentally across additional modalities.

%% file: appendix/appendix.tex
\appendix
\newcommand{\datasetid}[1]{\nolinkurl{#1}}

\section{Dataset Registry and Provenance}
\label{app:datasets}

Table~\ref{tab:dataset_registry_a}--\ref{tab:dataset_registry_c} distinguish the
full source object from the object actually supplied at runtime.  Fixed subsets
contain observed records.  All inferential analyses retain the donor, sample,
mouse, or animal as the independent unit, and population-level estimates from
unequal-probability subsets use the recorded sampling weights.

\begin{table}[htbp]
\centering
\caption{Dataset registry (D01--D04).  Dimensions are observations $\times$
features.  ``Unit'' denotes the highest-level unit available for inference.}
\label{tab:dataset_registry_a}
\scriptsize
\begin{tabularx}{\linewidth}{@{}lY>{\RaggedRight\arraybackslash}p{.17\linewidth}YYl@{}}
\toprule
ID & Dataset and modality & Source size & Runtime object & Unit and design & Topics \\
\midrule
D01 & Mouse post-influenza lung, 10x 3' v3 scRNA-seq & $123{,}154\times52{,}445$ & Full object, same size & 25 sample/donors; eight sacrifice-day labels; two homeostasis donors & 01--02 \\
D02 & Human LUAD histological subtypes, 10x 3' v3 scRNA-seq & $117{,}266\times57{,}398$ & Full object, same size & 18 donors; four recorded histological subtypes & 03--04 \\
D03 & Untreated TNBC, 10x 3' v2/v3 scRNA-seq & $427{,}823\times32{,}354$ & Fixed 50,000-cell subset & 101 donors; pCR, RD, and Excluded labels; two assays & 05--06 \\
D04 & Healthy human kidney, Slide-seqV2 & $677{,}256\times32{,}014$ & Fixed 50,000-spot subset & 9 donors, 17 samples, 34 donor-section units; cortex/medulla & 07--08 \\
\bottomrule
\end{tabularx}
\end{table}

\begin{table}[htbp]
\centering
\caption{Dataset registry (D05--D09).}
\label{tab:dataset_registry_b}
\scriptsize
\begin{tabularx}{\linewidth}{@{}lY>{\RaggedRight\arraybackslash}p{.17\linewidth}YYl@{}}
\toprule
ID & Dataset and modality & Source size & Runtime object & Unit and design & Topics \\
\midrule
D05 & Mouse ovary, Slide-seqV2 & $608{,}096\times29{,}286$ & Fixed 1/10 subset, $60{,}809\times29{,}286$ & 22 mice; Young/Middle/Old $=9/6/7$; Estrus/Metestrus $=15/7$ & 09--10 \\
D06 & Mouse brain aging atlas, MERFISH & $378{,}918\times374$ & Fixed 1/10 subset, $37{,}891\times374$ & 12 donors; three ages; eight regions; targeted 374-gene panel & 11--12 \\
D07 & Human fetal cortex in Down syndrome, 10x Multiome-derived RNA object & $248{,}998\times35{,}477$ & Fixed 1/10 subset, $24{,}899\times35{,}477$ & 30 donors, 15 control/15 DS; three developmental-stage bins & 13--14 \\
D08 & Adult human kidney, processed scATAC-seq & $27{,}034\times19{,}515$ & Full processed object & 5 donors; archived dataset & retired \\
D09 & Mouse vascular smooth muscle, processed scATAC-seq & $87{,}718\times18{,}922$ & Full object, same size & 23 animals; control/Tcf21-KO $=14/9$; partially crossed genotype, HFD, and time & 16 \\
\bottomrule
\end{tabularx}
\end{table}

\begin{table}[htbp]
\centering
\caption{Dataset registry (D10--D13).}
\label{tab:dataset_registry_c}
\scriptsize
\begin{tabularx}{\linewidth}{@{}lY>{\RaggedRight\arraybackslash}p{.17\linewidth}YYl@{}}
\toprule
ID & Dataset and modality & Source size & Runtime object & Unit and design & Topics \\
\midrule
D10 & Human ALS lumbar spinal cord, mixed 10x 3' v3/multiome technologies, analyzed as RNA & $62{,}711\times35{,}467$ & Full object, same size & 12 donors, 6 ALS/6 control; assay may be confounded with disease & 17--18 \\
D11 & Mouse neural crest/PNS neurons, sci-RNA-seq3 & $103{,}999\times45{,}525$ & Fixed 1/10 subset, $10{,}399\times45{,}525$ & 65 donors; 43 day labels; 16 experimental batches; 6 cell classes & 19 \\
D12 & Fresh 68k PBMC Donor A, filtered scRNA-seq matrix & $68{,}579\times32{,}738$ & Converted full CSR object, same size & One sample; no donor, disease, cell-type, or batch metadata & 20 \\
D13 & Human SLE PBMC, 10x 3' v2 scRNA-seq & source size unavailable in the audit record & Local $50{,}000\times30{,}172$ subset & 261 donors; SLE/normal; four processing cohorts; 11 cell types & 15 \\
\bottomrule
\end{tabularx}
\end{table}

\subsection{Dataset sources and scientific scope}

\begin{description}[leftmargin=2.2cm,style=nextline]
\item[D01] \citet{niethamer2025longitudinal}, \textit{Cell Stem Cell}; CELLxGENE collection
\datasetid{606dc65c-ebd8-4f93-ac86-d0789c04863f}.  Sacrifice day defines a
cross-sectional time point.  Analyses compare sample composition and
within-compartment transcriptional state at each sacrifice time.

\item[D02] \citet{lee2026defining}, \textit{Experimental Hematology \& Oncology}; CELLxGENE
collection \datasetid{0bebef1a-4607-4584-9070-dacf89a0d635}.  Subtype sample sizes
are approximately 6, 5, 4, and 3 donors, and all inferential comparisons use the
donor as the independent unit.

\item[D03] \citet{yan2026ecotypes}; CELLxGENE collection
\datasetid{ceef2841-5333-46ac-92ef-ccbe0c20fe55}, ``Single-cell atlas of untreated
human triple negative breast cancer.''  The subset was sampled without
replacement with seed \texttt{20260913}, preserving donor coverage and recording
source row, sampling probability, and weight.  The Excluded category is omitted
from the primary pCR-versus-RD comparison.

\item[D04] \citet{marshall2022high}, \textit{iScience}; CELLxGENE collection
\datasetid{8e880741-bf9a-4c8e-9227-934204631d2a}.  Sections are modeled as
measurements nested within donors.

\item[D05] \citet{lan2026aging}, \textit{Nature Aging}; CELLxGENE collection
\datasetid{ed04d975-b0f9-4527-ba1d-7c249ba7b8a0}.
The fixed subset uses seed \texttt{20260914} and retains all mice, stages,
pucks, segments, and cell-type strata.  Analyses use mice as independent units,
treat spots as nested observations, and account for the observed imbalance
between age and estrous stage.

\item[D06] \citet{allen2023molecular}, \textit{Cell}; CELLxGENE collection
\datasetid{31937775-0602-4e52-a799-b6acdd2bac2e}.  Analyses are restricted to the
374 measured genes, and the two stored coordinate representations are verified
separately before use.

\item[D07] \citet{lattke2026single}, \textit{Nature Medicine}; CELLxGENE collection
\datasetid{0e9fd1d3-ef4c-47c6-a2e4-ef4bfadf7c79}.  The runtime analysis uses the
RNA matrix and interprets its scores as transcriptional associations.  Paired
accessibility analysis requires an ATAC matrix or fragment file.

\item[D08] \citet{muto2021single}, \textit{Nature Communications}; CELLxGENE collection
\datasetid{9b02383a-9358-4f0f-9795-a891ec523bcc}.

\item[D09] \citet{li2026vascular}, \textit{Nature Communications}; CELLxGENE collection
\datasetid{7a3044e4-6b16-4693-9504-212d9a573f80}.
The matrix may represent peaks, gene scores, or another processed feature space;
this semantics is resolved before analysis.  The animal is the inferential unit.

\item[D10] \citet{takeuchi2026single}, \textit{Brain}; CELLxGENE collection
\datasetid{0986e4cd-7a58-405d-9b91-4b199bb4124e}.
The dataset contains 12 donors, and disease--assay overlap determines which
comparisons are estimable.

\item[D11] \citet{qiu2024single}; \textit{Major cell cluster: Neural crest (PNS neurons)}; CELLxGENE
collection \datasetid{45d5d2c3-bc28-4814-aed6-0bb6f0e11c82}.
The subset uses seed \texttt{20260914}, preserves all 326 observed joint strata,
and records sampling weights.  Developmental interpretation is based on
donor-level concordance after accounting for the structured relationship between
day and experimental batch.

\item[D12] \citet{zheng2017massively}; 10x Genomics, \textit{Fresh 68k PBMCs Donor A}.  The filtered Matrix
Market object was transposed to cells $\times$ genes and stored as float32 CSR.
The single-sample study evaluates representation stability across preprocessing
and modeling choices.

\item[D13] \citet{perez2022single}; CELLxGENE collection
\datasetid{436154da-bcf1-4130-9c8b-120ff9a888f2}.
\end{description}
\section{Experimental Protocol and Reproducibility}
\label{app:protocol}

This appendix documents the experimental protocol, dataset provenance, topic
pool, alignment contract, execution stages, and fixed prompt templates used by
\modelname{}.  Topic text, inspected schemas, retrieved literature, contracts,
executable code, numerical results, and figures are run-specific inputs; the
control instructions reproduced in Appendix~\ref{app:prompts} are fixed
templates.  All primary, auxiliary, validation, and falsification experiments
use observed data; resampling operates on observed experimental units.

\subsection{End-to-end task}

Each run starts from a topic seed and a declared local dataset.  The system (i)
inspects the schema and prepares a read-only data card, (ii) retrieves relevant
scientific knowledge, (iii) proposes candidate studies, (iv) freezes a Research
Contract before examining experimental results, (v) selects one root after
bounded probes, (vi) executes four artifact-separated analysis stages, and
(vii) compiles citations, figures, and a manuscript from recorded evidence.
Cells or spots are treated as nested observations; the independent inferential
unit is the donor, sample, mouse, animal, or other experimental unit specified
by the topic and contract.

\subsection{Systems, generations, and scoring}

The benchmark evaluation covers 20 topics with five configurations:
\modelname{} with Gemini and GPT backbones, OpenScientist with GPT, and AI
Scientist v1 with Gemini and GPT.  Each topic--configuration pair contributes
three runs to the benchmark. We score one manuscript per run, for a total of
300 manuscripts (60 per configuration). We pair configurations by topic
using the mean of the three manuscript scores.
A single automated reviewer (Claude Opus 5), blinded to system identity,
scores each compiled PDF on seven dimensions from 1 to 10:
Novelty, Soundness, Clarity, Significance, Reproducibility, Research Design
Coherence, and Data--Conclusion Traceability.  The composite score is the
unweighted arithmetic mean of these seven values.  This external scoring is
independent of internal drafting review.

\subsection{Topic-level uncertainty for the aggregate benchmark}
\label{app:benchmark_uncertainty}

We average the three manuscript scores within each topic and resample the 20
paired topics to estimate uncertainty.  Specifically, for system $s$ and topic
$t$, let $\bar y_{s,t}$ be the mean composite score of the three benchmark
manuscripts.  For configurations $A$ and $B$ in table order, we compute
\begin{equation}
\Delta_t = \bar y_{A,t} - \bar y_{B,t},
\end{equation}
and report the mean of the 20 topic-level differences computed from unrounded
topic means.  The 95\% confidence interval is the percentile interval from
100{,}000 nonparametric bootstrap resamples of the 20 topics, and
$p_{\mathrm{perm}}$ is the exact two-sided paired randomization $p$-value
obtained from all $2^{20}$ sign flips.

\begin{table}[htbp]
\centering
\caption{\textbf{Topic-level uncertainty for composite-score comparisons.}
Confidence intervals resample the 20 topics; $p_{\mathrm{perm}}$ is the exact
two-sided paired randomization $p$-value.  The $\Delta_t>0$ column counts
topics favoring the first system; the first comparison also has one tie.}
\label{tab:topic_level_uncertainty}
\footnotesize
\setlength{\tabcolsep}{3.5pt}
\begin{tabular*}{\linewidth}{@{\extracolsep{\fill}}lcccc@{}}
\toprule
\textbf{Comparison} & \textbf{Mean $\Delta_t$} & \textbf{95\% CI} & \textbf{$\Delta_t>0$} & \textbf{$p_{\mathrm{perm}}$} \\
\midrule
\modelname{}-Gemini $-$ OpenScientist & 1.04 & $[0.50, 1.53]$ & 15/20 & 0.0017 \\
\modelname{}-GPT $-$ OpenScientist & 0.81 & $[0.45, 1.11]$ & 19/20 & 0.0004 \\
\modelname{}-Gemini $-$ AI Scientist-Gemini & 1.61 & $[1.24, 1.94]$ & 19/20 & $<0.0001$ \\
\modelname{}-GPT $-$ AI Scientist-GPT & 1.51 & $[1.03, 1.97]$ & 19/20 & $<0.0001$ \\
\modelname{}-Gemini $-$ \modelname{}-GPT & 0.23 & $[-0.32, 0.74]$ & 12/20 & 0.418 \\
\bottomrule
\end{tabular*}
\end{table}

The confidence intervals for all four system--baseline comparisons lie
above zero. The interval for the difference between the Gemini and GPT backbones of \modelname{} (6.47 vs.\ 6.24) includes zero. Resampling topics with the reviewer held fixed
measures variation across topics.

\newpage
\subsection{Run records and audit trail}

For every run, the minimum reproducibility record contains the topic identifier,
source seed path and SHA-256, frozen runtime seed and SHA-256, batch directory,
actual H5AD path and SHA-256, H5AD dimensions, biological unit, exposure and
outcome, primary comparison, exclusions, Research Contract, software/model
configuration, random seeds, artifact catalog, terminal status, and manuscript.

\section{Topic Seed Pool}
\label{app:topics}

The topic seed pool is summarized below at the level of the research question.
Detailed seed text and run-specific analysis specifications are maintained in
the supplementary materials; empirical outcomes are recorded separately for
each run.

\begin{table}[htbp]
\centering
\caption{\textbf{Topic seed pool.} High-level research questions used to
initialize the benchmark runs.}
\label{tab:topic_seed_pool}
\small
\begin{tabularx}{\linewidth}{@{}p{0.077\linewidth}Y@{}}
\toprule
\textbf{ID} & \textbf{High-level topic seed} \\
\midrule
T01 & Lung recovery---recruitment versus within-compartment repair \\
T02 & Lung recovery coordination beyond shared time and markers \\
T03 & LUAD histology---immune recruitment versus immune state \\
T04 & LUAD histological signatures---transportability versus patient idiosyncrasy \\
T05 & TNBC response signals beyond assay and composition \\
T06 & TNBC immune heterogeneity beyond sampling depth \\
T07 & Kidney regional biology versus section sampling \\
T08 & Kidney regional signatures across sections and donors \\
T09 & Ovarian aging and cycle---composition versus state \\
T10 & Ovarian physiological signal versus sampling variation \\
T11 & Brain aging---shared versus region-specific biology \\
T12 & Microglial aging---cross-region transfer versus regional identity \\
T13 & Down syndrome cortex---developmental timing versus disease-associated RNA \\
T14 & Down syndrome RNA programs across developmental stages \\
T15 & Protocol-invariant SLE representations \\
T16 & SMC perturbation---redistribution versus chromatin-state change \\
T17 & ALS RNA signals beyond cell loss and assay differences \\
T18 & ALS assay correction---benefit versus signal removal \\
T19 & Neural crest development---progression versus batch alignment \\
T20 & PBMC structure---preprocessing stability versus algorithmic imposition \\
\bottomrule
\end{tabularx}
\end{table}

\Needspace{.22\textheight}
\section{Research Contract and Stage-Separated Execution}
\label{app:contract}

Before full execution, every proposal is converted to a frozen Research
Contract.  The contract records the pre-experiment specification before full
result inspection.  It contains the research question, hypothesis, unit of
inference, target population, included and excluded comparison groups, primary
estimand, and a primary metric with an explicit numerator, denominator,
aggregation, direction, analysis unit, and interpretation.  It further records
full-data and resampling decision rules (statistical threshold, effect threshold,
direction requirement, and multiplicity scope), covariates/exposures,
feasibility checks, no more than two required execution-critical falsification
tests, success and failure criteria, required raw records, assumptions, and the
evidence basis for consequential design choices.

\subsection{Semantic and deterministic validation}

The contract is generated in four repairable blocks: \emph{core},
\emph{inference}, \emph{controls}, and \emph{bindings}.  The language model
supplies all semantic choices, while the compiler adds measured execution facts.
Provider-native schemas enforce
types and required fields.  A separate semantic review compares the complete
contract with the topic, proposal, measured feasibility, and retrieved evidence.
It requests revision only for a concrete supported inconsistency; genuinely
undecidable cases return \texttt{insufficient\_information} and may proceed.

\subsection{Four analysis stages}

\begin{enumerate}[leftmargin=*,itemsep=2pt]
\item \textbf{Stage 1: cohort and primary analysis.}  Freeze the cohort,
hypothesis-specific exposure/features, primary estimand, and minimum model
diagnostic.  Schema discovery and identifier normalization are performed once.
\item \textbf{Stage 2: resampling validation.}  Apply the prespecified
resampling rule at the true inferential unit and retain every valid resample,
including unit assignments, seeds, and recomputable records.
\item \textbf{Stage 3: required falsification.}  Run only the one or two
contracted execution-critical null, permutation, or negative-control tests on
frozen upstream artifacts.
\item \textbf{Stage 4: sensitivity and ablation.}  Evaluate prespecified or
scientifically motivated robustness analyses without replacing the primary
estimand.  Plotting and writing occur only after this stage and consume saved
artifacts rather than recomputing statistics.
\end{enumerate}

Each downstream stage starts from a run-scoped artifact catalog and receives
already loaded immutable objects.  Downstream computation is restricted to the
assigned stage and its registered upstream artifacts.  Permutations are kept
distinct from donor/patient resampling, and all required raw records are indexed.

\subsection{Reflection, mutation, and terminal outcomes}

Bounded root probes provide advisory evidence to a separate selector.  Promotion
uses importance, novelty, feasibility, diversity, and the likelihood of
interpretable execution.  Preliminary effect size and $p$-value are outside the
promotion criterion.  After full execution, positive, negative, null,
borderline, underpowered, and sensitivity-dependent results proceed to reporting.
Mutation is reserved for a structural failure such as an unmeasurable estimand,
an unidentifiable required comparison, a principled falsification, or execution
of the wrong data, unit, outcome, or definition.  A mutation preserves the
observed data source and updates the contract leaves justified by that failure.

The terminal review asks whether the declared question and estimand remain
identifiable and reportable from the observed evidence.  Its scope is structural
validity; novelty, effect direction, interval width, venue judgment, and optional
analyses remain reporting considerations.  Runs with support, non-support, or
insufficient evidence pass to writing with the corresponding limitations.

\clearpage
\input{appendix/casestudy_details.tex}

\section{Fixed Prompt Templates}
\label{app:prompts}

\input{appendix/prompt_templates.tex}

\clearpage
\section{Original Case Study Manuscripts}
\label{app:original_casestudies}

This appendix reproduces the unedited manuscripts for the cases in
Appendix~\ref{app:casestudy}. The conference and review headers come from
the generation template and carry no submission or review status.

\begin{description}[leftmargin=2.8cm,style=nextline]
\item[Topic 01] Post-influenza lung recovery; 8 source pages.
\item[Topic 07] Human kidney zonation; 8 source pages.
\item[Topic 17] ALS spinal-cord dysregulation; 7 source pages.
\end{description}

Some estimates differ between plots, captions and tables in the original manuscripts.

\clearpage
\includepdf[pages=-,fitpaper=true,pagecommand={\thispagestyle{empty}}]{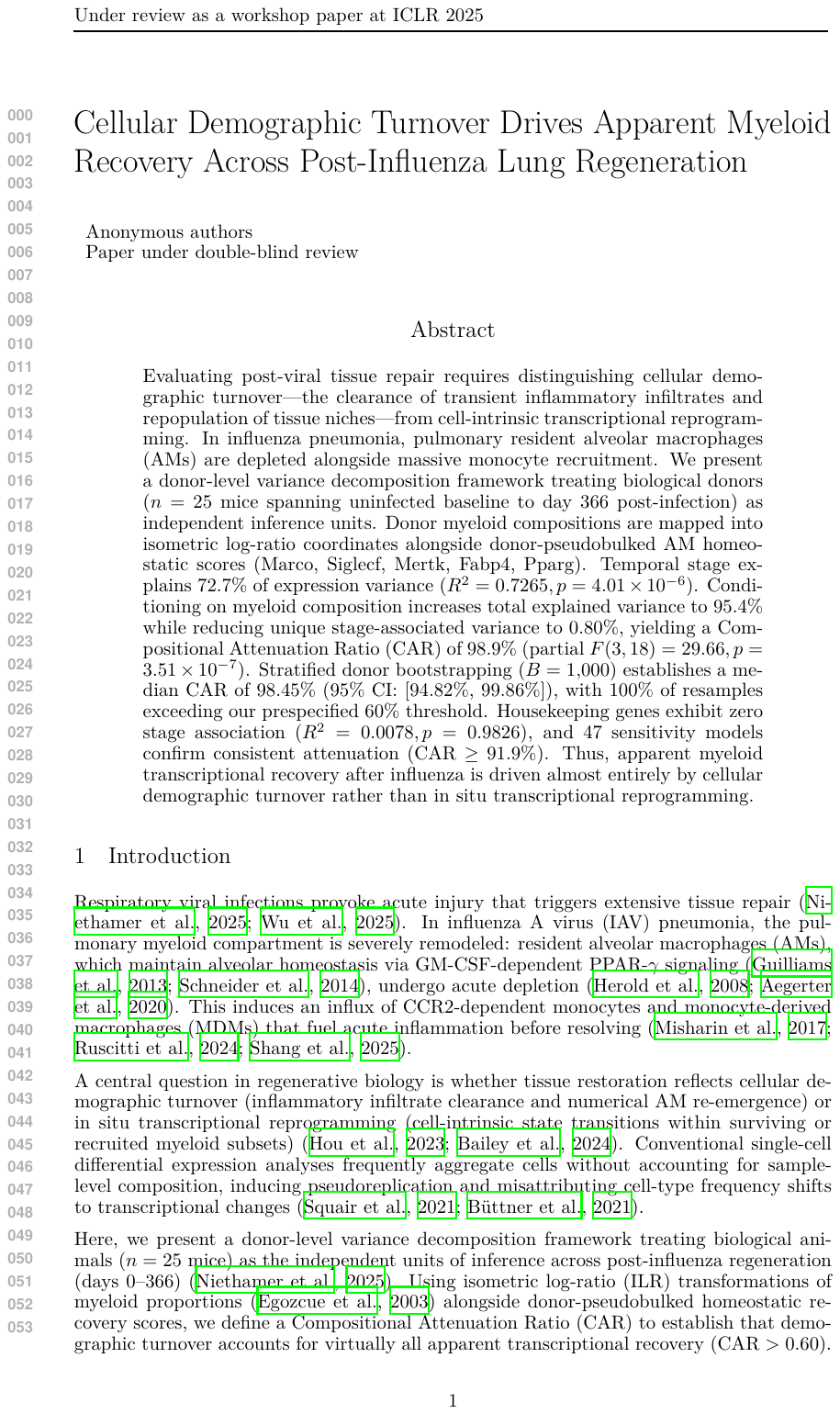}
\includepdf[pages=-,fitpaper=true,pagecommand={\thispagestyle{empty}}]{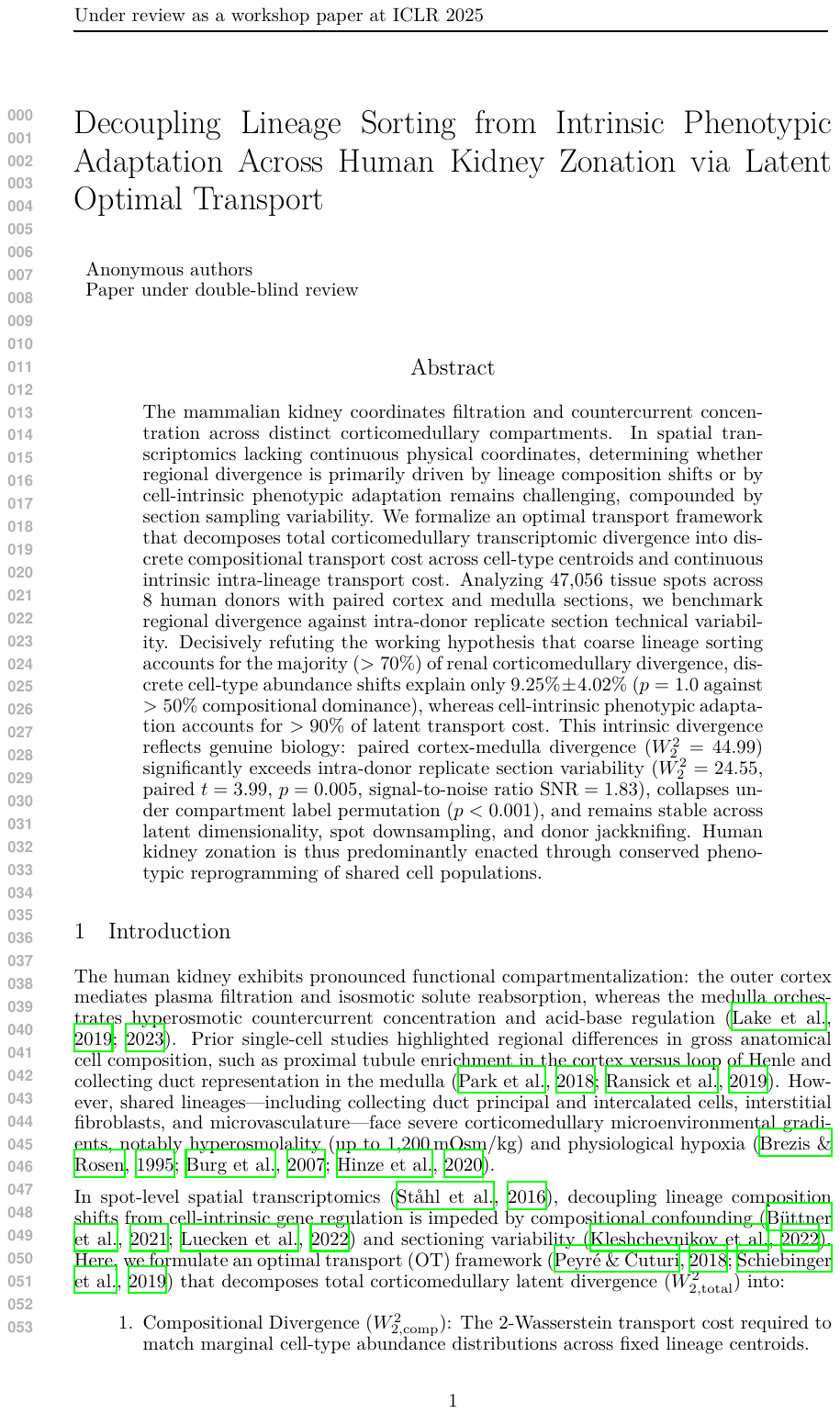}
\includepdf[pages=-,fitpaper=true,pagecommand={\thispagestyle{empty}}]{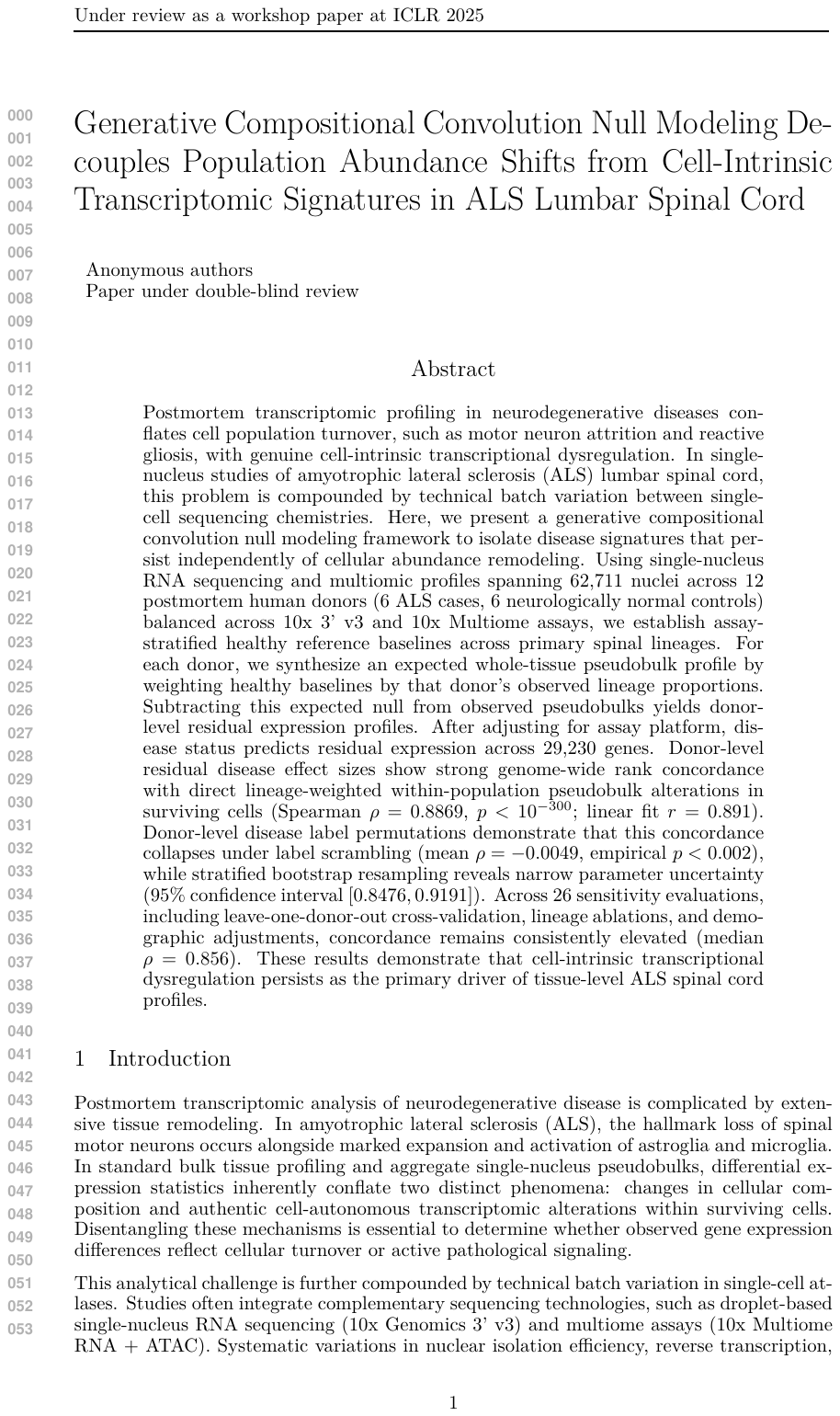}

%% file: appendix/casestudy_details.tex
\section{Detailed Case Studies}
\label{app:casestudy}
\captionsetup{hypcap=false}

We selected Gemini-generated manuscripts from the 20-topic evaluation
pool covering scRNA-seq (T01), Slide-seqV2 (T07) and snRNA-seq (T17).
Selection criteria included a concrete biological question, an appropriate
experimental unit, an explicit primary estimand, falsification or
permutation controls, donor-level resampling or leave-one-unit-out
validation, and sensitivity analyses that preserved the primary estimand.
The results and figure panels come from the manuscripts in
Appendix~\ref{app:original_casestudies}.

\begin{casestudybox}{1}{Post-influenza lung recovery}
\begin{researchquestionbox}
\textbf{Question.} Does apparent transcriptional recovery after influenza
reflect within-cell-type reprogramming or changes in myeloid composition?

\medskip
\textbf{Cohort.} The source study analyzes 123,154 lung cells from 25 mice
across four stages: baseline (day 0, $n=2$), acute injury (days 6 and 11,
$n=7$), subacute repair (days 19 and 25, $n=6$), and late convalescence (days
42, 90, and 366, $n=10$). The donor-level analysis retains 10,885 myeloid
cells.
\end{researchquestionbox}

\begin{methodsbox}
Raw counts are aggregated within the myeloid compartment for each mouse and
normalized to donor-pseudobulk logCPM, avoiding cell-level pseudoreplication.
The four annotated lineages are alveolar macrophages (AMs), monocytes/MDMs,
interstitial macrophages, and dendritic cells/granulocytes. Their proportions
are transformed to three isometric log-ratio (ILR) coordinates. The outcome is
the standardized donor score for the AM homeostatic genes Marco, Siglecf,
Mertk, Fabp4, and Pparg.

Three nested regressions compare stage alone, composition alone, and stage plus
ILR coordinates. The source defines the compositional attenuation ratio as
\[
\mathrm{CAR}=\frac{R^2_{\mathrm{stage}}-\Delta R^2_{\mathrm{stage}}}
{R^2_{\mathrm{stage}}},\qquad
\Delta R^2_{\mathrm{stage}}=\max(0,R^2_{\mathrm{full}}-R^2_{\mathrm{comp}}).
\]
Stage-stratified donor bootstrap, donor-stage permutation, a housekeeping-gene
negative control, and 47 sensitivity specifications test representation and
cohort dependence.
\end{methodsbox}

\begin{keyresultsbox}
The stage-only model explains $R^2=0.7265$ of the AM score variance. ILR
composition alone explains $R^2=0.9460$, and the combined model explains
$R^2=0.9540$ (adding ILR composition to the stage model yields partial
$F(3,18)=29.66$, $p=3.51\times10^{-7}$). Thus, the unique stage contribution is
$0.0080$ (0.80\%), corresponding to a point estimate of $\mathrm{CAR}=0.9890$
(98.90\% attenuation). Across 1,000 stratified donor bootstrap samples, the
median CAR is 98.45\% (95\% CI [94.82\%, 99.86\%]); every resample exceeds the
prespecified 60\% threshold. The housekeeping control has $R^2=0.0078$ and
$p=0.9826$, while the plotted AM fraction correlates with the homeostatic score
at $r=0.919$.

\end{keyresultsbox}

\begin{casefigures}
\begin{center}
\includegraphics[width=\linewidth]{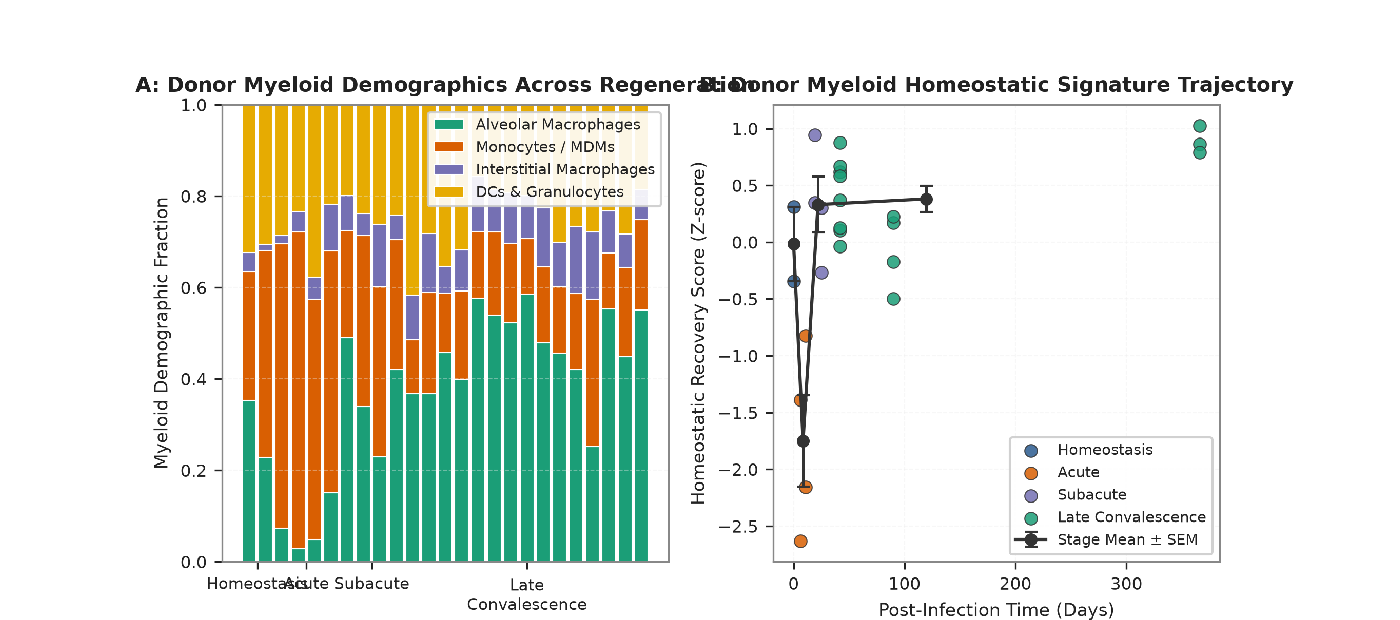}
\captionof{figure}{Source Figure 1. Donor myeloid composition and the
donor-pseudobulk homeostatic score across post-influenza regeneration.}

\medskip
\includegraphics[width=\linewidth]{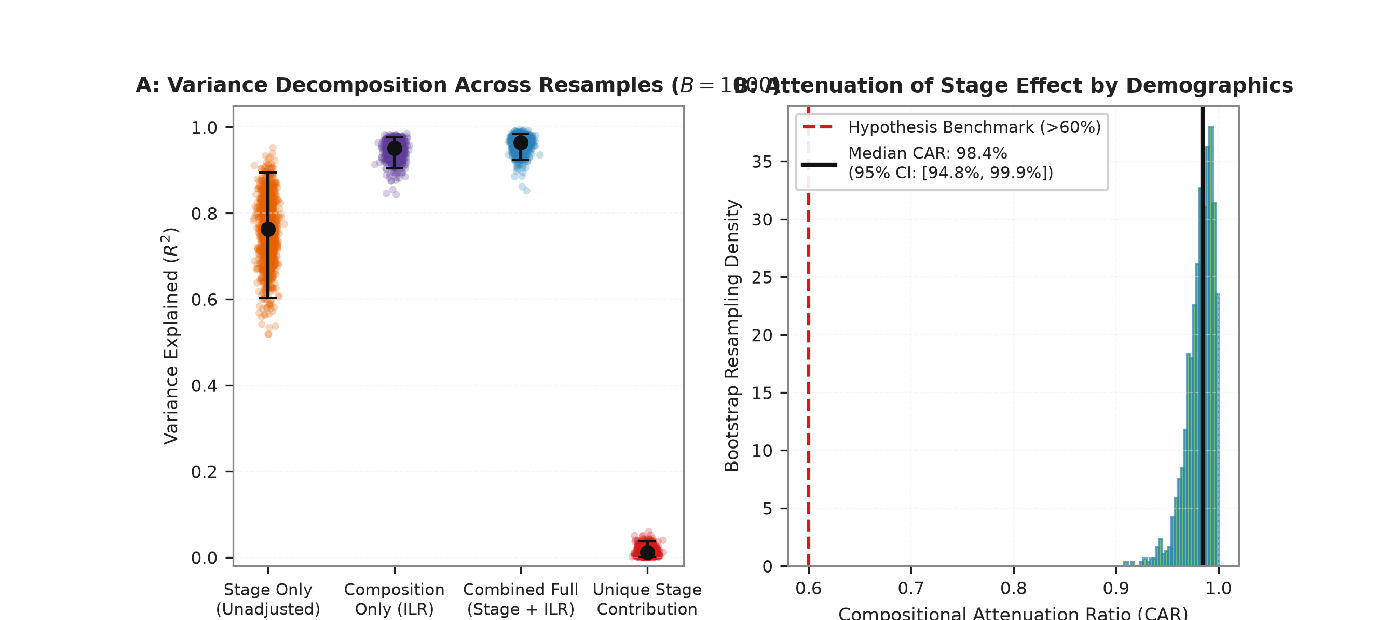}
\captionof{figure}{Source Figure 2. Bootstrap variance decomposition and the
distribution of the compositional attenuation ratio.}
\end{center}

In this cross-sectional mouse atlas, differences in myeloid composition
account for most of the variation in the homeostatic score across stages.
After adjustment for composition, stage explains little additional variation.

\par\small\sffamily\color{csMuted}\textbf{Source paper:} Topic 01, ``Cellular Demographic Turnover Drives
Apparent Myeloid Recovery Across Post-Influenza Lung Regeneration.''
\end{casefigures}
\end{casestudybox}

\clearpage

\begin{casestudybox}{2}{Human kidney zonation}
\begin{researchquestionbox}
\textbf{Question.} How much of the cortex--medulla transcriptomic difference is
associated with lineage composition, and how much with differences within lineages?

\medskip
\textbf{Cohort.} The source study starts from 50,000 Slide-seqV2 spots in 34
donor-section units. Eight human donors have paired cortex and medulla sections
and intra-compartment replicate sections; 47,056 spots remain after the paired
design is applied, with 4,337--10,750 spots per donor.
\end{researchquestionbox}

\begin{methodsbox}
Each cortex and medulla distribution is embedded in a low-dimensional
transcriptomic space. The squared 2-Wasserstein distance gives total regional
divergence. A discrete optimal-transport problem over annotated cell-type
centroids gives the compositional transport cost, and the residual is the
intrinsic within-lineage transport cost. The primary estimand is the donor
compositional fraction
\[
\rho_k = W^2_{2,\mathrm{comp}}/W^2_{2,\mathrm{total}}.
\]
The study also compares cortex--medulla divergence with replicate-section
divergence, then uses donor bootstrap, within-donor label permutations, spot
subsampling, latent-dimension perturbations, and donor jackknife analyses.
\end{methodsbox}

\begin{keyresultsbox}
Across donors, total divergence is $W^2_{2,\mathrm{total}}=44.99\pm5.86$,
compositional transport is $4.14\pm1.83$, and intrinsic transport is
$40.85\pm4.67$. The donor-balanced compositional fraction is
$\bar\rho=0.0925\pm0.0402$ (9.25\%), ranging from 3.84\% to 14.81\% and
remaining below 50\% in all eight donors. The regional signal exceeds
replicate-section variation ($\mathrm{SNR}=1.833\pm0.651$, paired $t=3.99$,
$p=0.005$).

\end{keyresultsbox}

\begin{casefigures}
\begin{center}
\includegraphics[width=\linewidth]{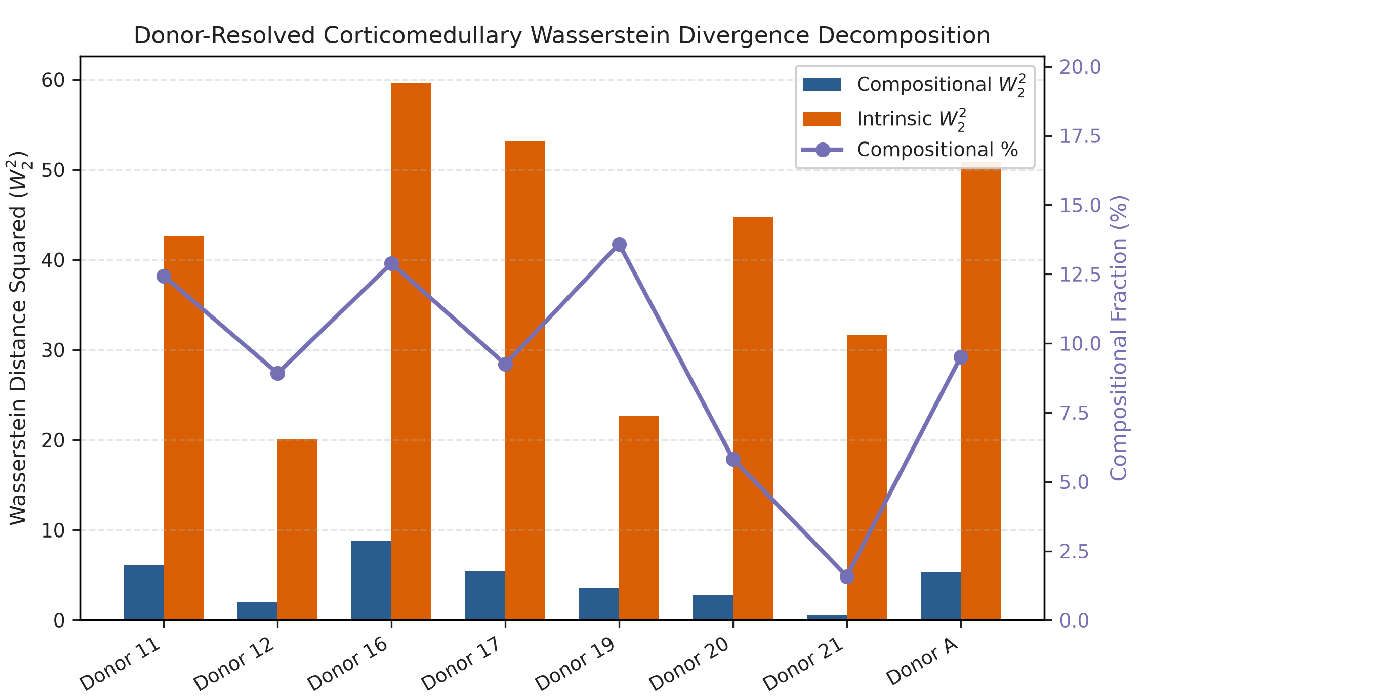}
\captionof{figure}{Source Figure 1. Donor-resolved Wasserstein decomposition;
intrinsic intra-lineage transport dominates for every donor.}

\medskip
\includegraphics[width=\linewidth]{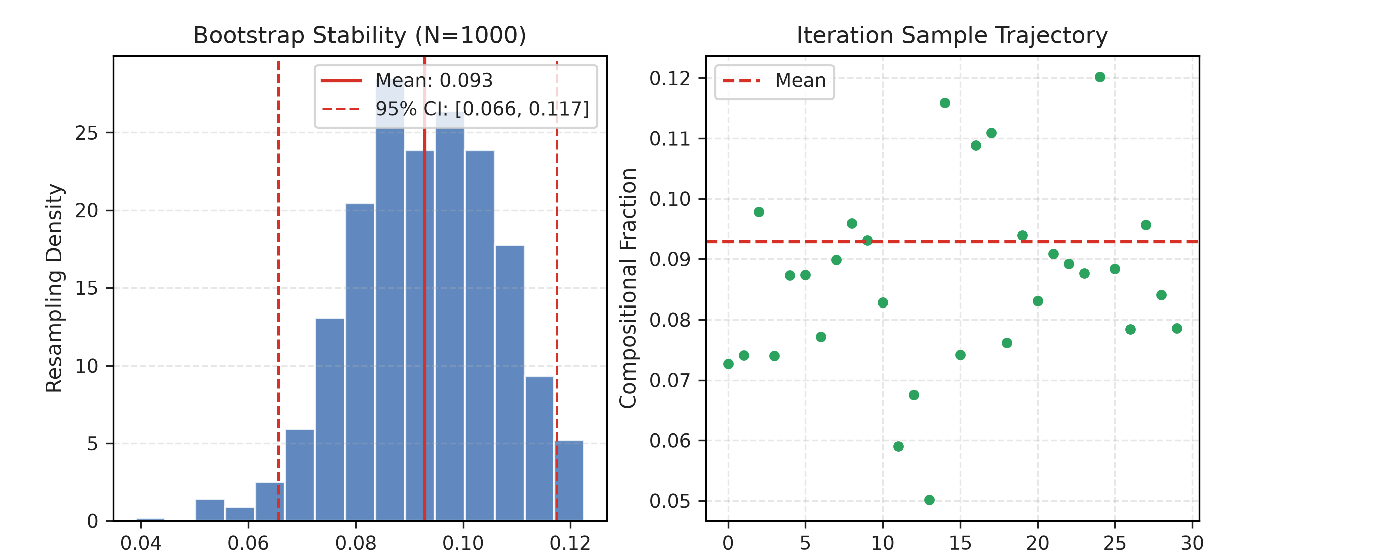}
\captionof{figure}{Source Figure 2. Donor bootstrap stability of the
compositional fraction.}
\end{center}

Across 1,000 donor bootstrap samples, the mean fraction is 0.0929 (95\% CI
[0.0656, 0.1175]). The SNR interval is [1.393, 2.231], and 91.1\% of resamples
pass the regional-versus-replicate test. Within-donor compartment-label
permutation reduces total divergence to $2.83\pm0.74$. The transport model attributes
most of the cortex--medulla divergence to differences within lineages.

\par\small\sffamily\color{csMuted}\textbf{Source paper:} Topic 07, ``Decoupling Lineage Sorting from Intrinsic
Phenotypic Adaptation Across Human Kidney Zonation via Latent Optimal
Transport.''
\end{casefigures}
\end{casestudybox}

\clearpage

\begin{casestudybox}{3}{ALS spinal-cord dysregulation}
\begin{researchquestionbox}
\textbf{Question.} Can disease-associated tissue expression be separated into
cell-population abundance shifts and cell-intrinsic dysregulation in ALS?

\medskip
\textbf{Cohort.} The source study analyzes 62,711 lumbar spinal-cord nuclei
from 12 postmortem donors (6 ALS and 6 controls; 34,086 ALS and 28,625 control
nuclei). The cohort combines 10x 3' v3 and 10x Multiome profiles with disease
and assay represented in both clinical groups.
\end{researchquestionbox}

\begin{methodsbox}
For each assay and lineage, healthy control donors define an assay-stratified
baseline profile. A donor-specific compositional null profile is the weighted
sum of those baselines using the donor's observed lineage proportions. The
observed tissue pseudobulk minus this null gives a residual expression profile.
Per-gene OLS models regress residuals on disease status and assay. As a direct
comparison, lineage-specific disease effects are combined with cohort-average
lineage weights. The primary estimand is the genome-wide Spearman correlation
between residual and within-lineage effect sizes.
\end{methodsbox}

\begin{keyresultsbox}
Residual and within-lineage disease effects agree across 29,230 genes
(Spearman $\rho=0.8869$; linear $r=0.891$). The assay covariate correlates
positively with residual disease effects ($r=0.405$) and negatively with
within-lineage effects ($\rho=-0.3123$).

\end{keyresultsbox}

\begin{casefigures}
\begin{center}
\includegraphics[width=\linewidth]{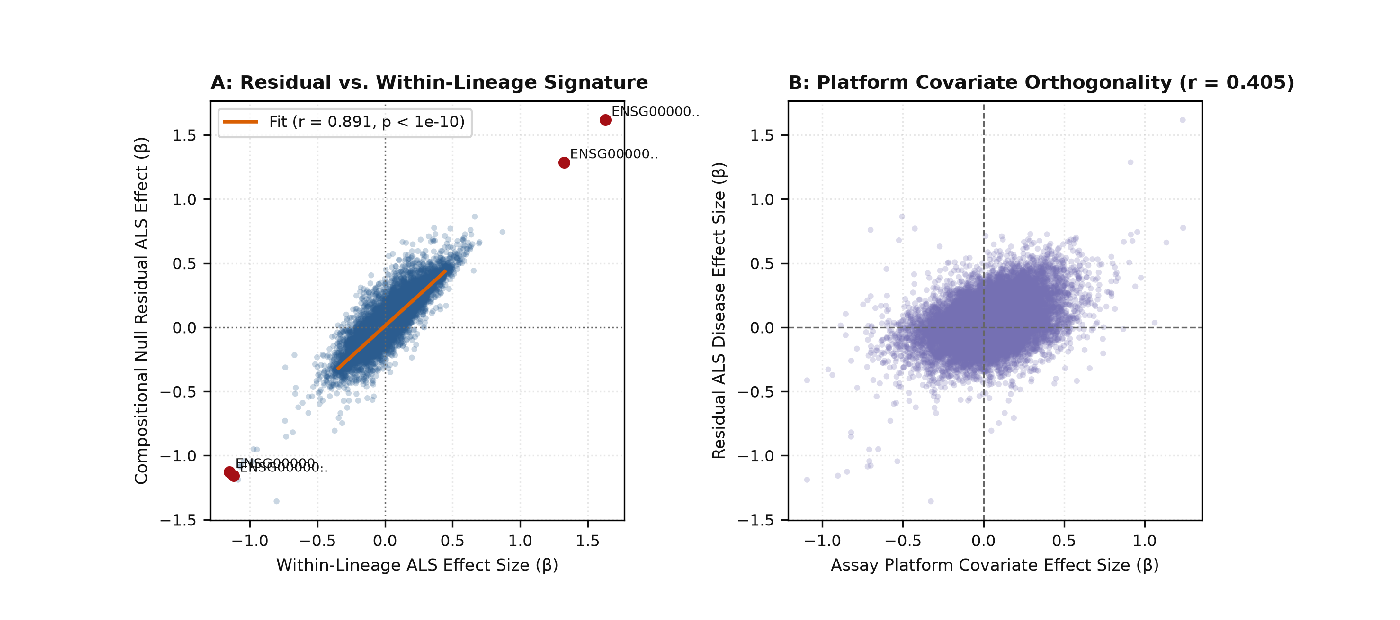}
\captionof{figure}{Source Figure 2. Residual disease effects track
within-lineage effects, while the platform covariate shows a distinct pattern.}

\medskip
\includegraphics[width=0.85\linewidth]{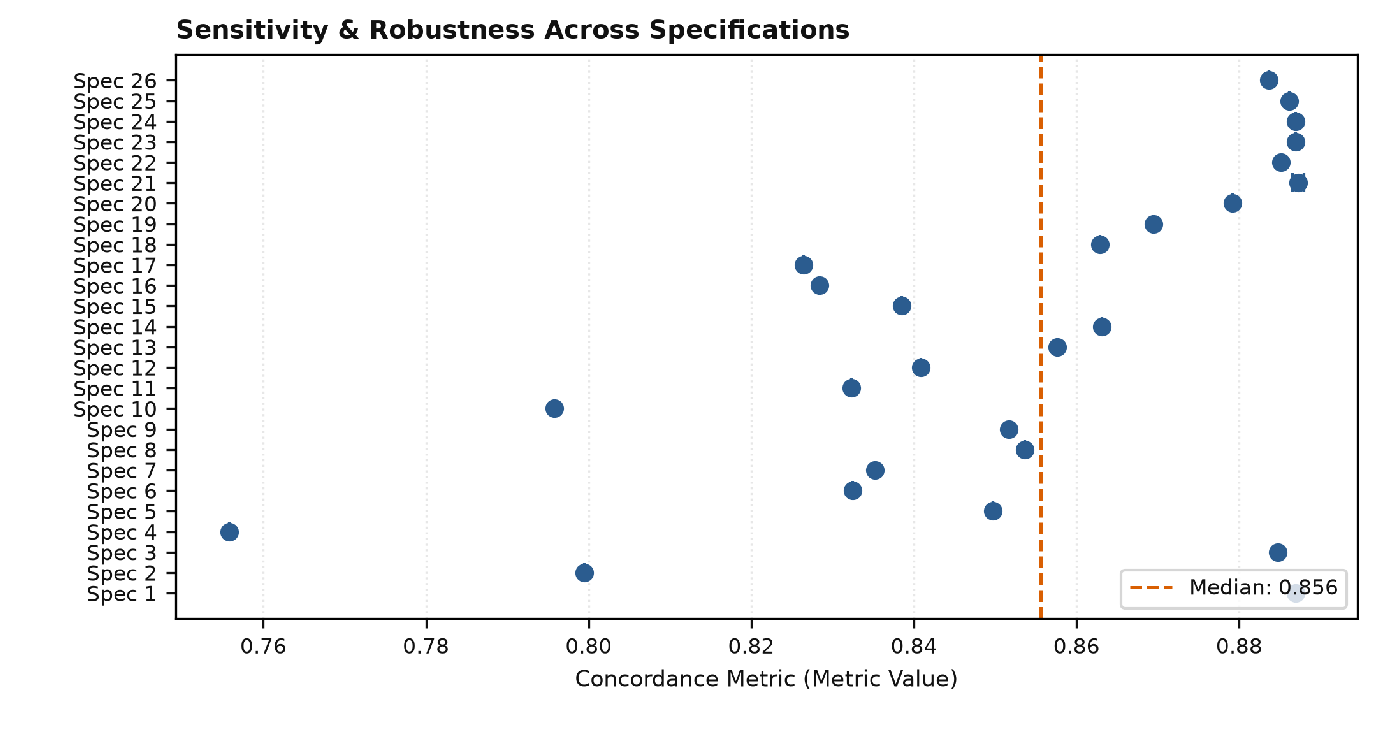}
\captionof{figure}{Source Figure 4. Concordance remains elevated across 26
sensitivity specifications; the dashed line marks the median.}
\end{center}

Stratified donor bootstrap gives 495 valid draws out of 500, with median
$\rho=0.8815$, standard deviation 0.0197, and 95\% interval [0.8476, 0.9191];
all valid draws exceed the prespecified $\rho\geq0.30$ threshold. In 500
disease-label permutations, the null is centered near zero (mean
$\rho=-0.0049$, SD 0.3277; empirical $p<0.002$). Across 26 sensitivity
analyses, the median concordance is 0.856. Across these analyses, the
composition-adjusted ALS signature tracks expression differences within
lineages in the postmortem samples.

\par\small\sffamily\color{csMuted}\textbf{Source paper:} Topic 17, ``Generative Compositional Convolution Null
Modeling for ALS Lumbar Spinal Cord.''
\end{casefigures}
\end{casestudybox}

\clearpage

\subsection*{Cross-case comparison}
Each study asks how cell composition shapes a tissue-level expression
pattern. In the lung, adjusting for myeloid composition weakens the
association between stage and the homeostatic score. In the kidney,
the transport model attributes most regional divergence to differences
within lineages. In the spinal cord, composition-adjusted disease effects
track within-lineage estimates across genes.

%% file: appendix/prompt_templates.tex
The following templates reproduce the fixed instructions used by the default
idea-evolution path.  Braced, upper-case names denote values injected at runtime.
Provider-native function schemas validate structured outputs; the instantiated
schema and payload are stored in the corresponding run archive.  The inventory
covers the default end-to-end path; legacy entry points remain in the source
archive.

\begin{table}[htbp]
\centering
\caption{Prompt inventory for the default end-to-end workflow.}
\label{tab:prompt_inventory}
\small
\begin{tabularx}{\linewidth}{@{}clY@{}}
\toprule
ID & Stage & Purpose \\
\midrule
P0 & Feasibility & Local schema scan and semantic data-card construction \\
P1 & Retrieval & Scientific query expansion for the local knowledge index \\
P2 & Ideation & Diverse candidate proposal generation \\
P3 & Alignment & Research Contract blocks, compilation, and semantic review \\
P4 & Evolution & Root selection, probe reflection, terminal review, and mutation \\
P5 & Experiment & Stage~1--4 code generation, debugging, and evidence review \\
P6 & Reporting & Memory, node selection, summaries, and evidence-only plots \\
P7 & Writing & Citations, LaTeX drafting, polishing, and figure consistency \\
P8 & Review & LLM manuscript review, meta-review, and VLM figure review \\
\bottomrule
\end{tabularx}
\end{table}

\paragraph{Runtime placeholders.}
Braced names inject the topic seed, inspected schema and data card, retrieved
knowledge, frozen Research Contract, code and execution artifacts, recorded
results and figure descriptions, Semantic Scholar results, and few-shot review
examples.  These run-specific values provide evidence-bearing context and are
not part of the fixed prompt text reproduced below.

\subsection{P0: global real-data boundary and data card}

The topic is augmented with the following real-data boundary.

\begin{promptbox}{P0-A \quad Global real-data boundary}
SYSTEM-WIDE REAL-DATA CONSTRAINT
Use only the real observed datasets declared in this Topic Seed. Synthetic or
simulated patients, cells, clonotypes, outcomes, labels, counts, neighborhoods,
and injected effects are prohibited in primary, auxiliary, validation, and
falsification experiments. Resampling observed experimental units is allowed.

RUN OUTPUT CONTRACT
An unmutated root idea that is promoted must run the complete Stage 1-4 search.
A result-guided scientific mutation must use the controller's deterministic
Research Contract invalidation boundary, reuse only unaffected parent artifacts,
and complete every remaining stage. Every successful path produces a four-page
ICBINB/workshop paper by default. The paper must still report the full experiment
and its limitations; page length does not reduce the required scientific modules.
\end{promptbox}

Inspected facts are injected as read-only planning context:

\begin{promptbox}{P0-B \quad Injected pre-contract data facts}
PRE-CONTRACT LOCAL DATA FACTS (system-generated, read-only):
{{PRECONTRACT_FACTS_JSON}}
These are observations, not scientific results. Do not optimize thresholds or
features against them or claim a biological finding.
\end{promptbox}

The data-card system instruction is:

\begin{promptbox}{P0-C \quad Data-card system instruction}
You interpret dataset schemas for scientific planning. Read every provided
column profile and map scientifically meaningful columns to roles using names,
dtypes, observed low-cardinality values, and matrix metadata together. Do not
infer roles from keyword rules. Do not invent columns, values, relationships,
or biological facts. High-cardinality values were intentionally omitted.
Produce one descriptive Data Card for all sources.
\end{promptbox}

The user supplies \texttt{INSPECTED DATASET FACTS:} followed by
\begin{center}
\texttt{\seqsplit{\{\{SCHEMA\_VERSION\_AND\_READY\_SOURCES\_JSON\}\}}}
\end{center}
If validation fails, the next call also contains the previous error, treats the
inspected namespace and column lists as authoritative, and accepts fields
defined by the \texttt{\seqsplit{BuildDatasetCard}} schema.

\subsection{P1: query expansion}

\begin{promptbox}{P1 \quad Query-expansion prompt}
System: You are a scientific retrieval component. Return only valid JSON. Do
not answer the research question. Return concise, established terminology that
can be passed to a local embedding retriever.

User: Expand this scientific question for local embedding retrieval.

Query:
{{QUERY}}

Return this JSON shape:
{
  "search_terms": ["specific English term or method name"],
  "research_tasks": ["analysis task"],
  "constraints": ["confounder, validity risk, or execution constraint"]
}

Use established English scientific terminology and tool names. Include useful
synonyms, but keep the combined output to at most {{MAX_QUERY_TERMS}} short
phrases.
\end{promptbox}

The three arrays are deduplicated and truncated to the configured maximum before
local embedding retrieval.

\subsection{P2: candidate proposal}

\begin{promptbox}{P2 \quad Candidate-proposal prompt}
System: Propose a creative and feasible scientific study that answers the Topic
Seed and differs from earlier candidates. Use retrieved literature and
scientific knowledge as optional sources of inspiration, prior-work awareness,
and methodological guidance; the proposal need not be derived from an existing
publication. It may instead originate from the biological question, observed
data structure, or your own scientific reasoning. Generate only the seven
narrative proposal fields. Specify the question, hypothesis, target population,
independent analysis unit, comparisons and proposed experiments clearly in that
narrative. Respect all Topic Seed constraints. Call SearchScientificKnowledge,
then FinalizeScientificProposal. The Research Contract and execution bindings
are generated in a separate pass. Do not generate those objects now or claim
unrun results.

User:
{{TOPIC_SEED}}

{{PRECONTRACT_FEASIBILITY_CONTEXT}}

Here are the proposals that you have already generated:
'''
{{PREVIOUS_PROPOSALS}}
'''

{{DOMAIN_KNOWLEDGE_CONTEXT}}

Begin by generating an interestingly new high-level research proposal that
differs from what you have previously proposed.
\end{promptbox}

The seven narrative fields are Name, Title, Short Hypothesis, Related Work,
Abstract, Experiments, and Risk Factors and Limitations.

\subsection{P3: Research Contract}

All four semantic blocks share the following scientific instruction.

\begin{promptbox}{P3-A \quad Shared Research Contract instruction}
Before finalizing, convert the research question into a Research Contract using
the retrieved literature/knowledge and your own scientific reasoning. This is a
pre-experiment commitment: do not tune it to results that have not been run.

The final idea must include a Research Contract object with exactly these
scientific components:
- research_question, hypothesis, unit_of_inference, target_population
- comparison_groups: explicit included and excluded groups
- primary_estimand
- primary_metric: name, formula, numerator, denominator, aggregation,
  analysis_unit, direction, and the exact interpretation supported by the value
- full_data_decision_rule: statistical_threshold, effect_threshold,
  direction_requirement, multiplicity_scope
- resampling_validation_rule: the same four fields plus
  valid_resample_definition and pass_fraction. Do not silently make this rule
  weaker than the full-data rule; explain any necessary difference.
- multiplicity_control and covariates_and_exposures
- data_feasibility_checks: objects with check, minimum_requirement, and
  failure_response
- falsification_tests: objects with test, rationale, acceptance_criterion, and
  required (boolean). Choose at most two required, execution-critical tests that
  can run from frozen upstream artifacts. Put other robustness analyses in
  Stage 4 sensitivity analysis or future work.
- success_criteria, failure_criteria, required_raw_records, assumptions
- evidence_basis: objects with source, finding, and contract_implication.

The contract must define what a negative or underpowered result means. Required
raw records must be sufficient to recompute every headline metric at its true
unit of inference, including each valid resampling unit rather than summaries
alone. Record measured values, unit assignments, seeds, parameters, and native
tool receipts, but never request SHA-256, checksums, file/content hashes,
code-tree hashes, or other file-integrity fingerprints.

Keep the implementation boundary explicit: Stage 1 prepares data and computes
the single primary analysis; Stage 2 performs resampling validation; Stage 3
runs only the required falsification controls; Stage 4 runs sensitivity/ablation
analyses. Plotting and manuscript writing happen after those modules and must
consume their saved artifacts rather than recomputing the study.
\end{promptbox}

Each block is requested using this payload:

\begin{promptbox}{P3-B \quad Contract-block payload}
TOPIC SEED:
{{TOPIC_SEED}}

{{PRECONTRACT_FEASIBILITY_CONTEXT}}

KNOWLEDGE EVIDENCE:
{{KNOWLEDGE_CONTEXT}}

SCIENTIFIC PROPOSAL:
{{PROPOSAL_JSON}}

ALREADY GENERATED CONTRACT BLOCKS:
{{PREVIOUS_BLOCKS_JSON}}

EXECUTION REFERENCES (facts and available choices):
{{COMPILER_CONTEXT}}

CURRENT BLOCK: {{core|inference|controls|bindings}}
Generate every field in this block. Scientific choices, including whether a
falsification test is required, must be made explicitly by you. The compiler
will only add fixed execution facts and will never fill a missing semantic value.

EXACT ARGUMENT SHAPE:
{{BLOCK_JSON_SCHEMA}}

CORRECTION FEEDBACK:
{{OPTIONAL_VALIDATION_OR_REVIEW_FEEDBACK}}
\end{promptbox}

The system then says: ``Generate only the requested semantic block. Supply every
required field yourself; the compiler cannot choose a semantic default.''
The completed contract is reviewed with the following instructions:

\begin{promptbox}{P3-C \quad Contract semantic review}
System: You are a scientific contract reviewer. Judge semantic consistency from
evidence, never from keyword presence. Do not redesign a study just because its
result might be negative.

User: Review the complete pre-experiment contract below. Interpret scientific
meaning; do not apply keyword rules. Return `revise` only for a concrete error
supported by the supplied evidence. Return `insufficient_information` when the
evidence cannot decide; that result permits continuation.

TOPIC: {{TOPIC_SEED}}
PROPOSAL: {{PROPOSAL_JSON}}
CONTRACT: {{CONTRACT_JSON}}
MEASURED FEASIBILITY: {{FEASIBILITY_CONTEXT}}
RETRIEVED EVIDENCE: {{KNOWLEDGE_CONTEXT}}
\end{promptbox}

\subsection{P4: idea evolution and terminal review}

Candidate roots are selected before results exist:

\begin{promptbox}{P4-A \quad Candidate-root selection}
You select research directions before any experimental result exists. Rank by
scientific importance, novelty, real-data feasibility, and pairwise diversity.
Never invent or assume experimental outcomes.

Select exactly {{ROOT_COUNT}} distinct roots from this complete candidate pool
using the same validated dataset interpretation supplied during candidate
generation.

DATASET CARD: {{DATASET_CARD_JSON}}
CANDIDATE POOL: {{COMPACT_CANDIDATE_POOL_JSON}}
\end{promptbox}

After bounded probes, a second selector chooses the root most likely to execute
and yield interpretable evidence.  Selection criteria exclude preliminary effect
size and $p$-value; null and inconclusive probes remain informative.  The terminal
review uses the following fixed instruction:

\begin{promptbox}{P4-B \quad Terminal scientific review}
You are the structured scientific terminal reviewer. This review runs after
Stage 4 sensitivity/validation and before citations or manuscript generation.
Decide only whether the declared primary question and prespecified estimand
remain identifiable and honestly reportable from the observed data. Do not
judge novelty, venue fit, writing quality, number of figures, citation count,
or whether the result is exciting. A result is allowed to be positive, negative,
null, inconclusive, underpowered, small-effect, borderline, or to disagree
across sensitivity analyses. These cases MUST return disposition=pass and can
be written as a null/inconclusive paper with limitations. A reviewer Reject, a
p-value above 0.05, a wide CI, low novelty, missing optional analysis, or an
unexpected result is never by itself a mutation reason.

Return disposition=mutate only for a structural case that prevents the original
primary question from being answered: (1) estimand mismatch; (2) unidentifiable
question because a required group/outcome/unit/key variable is absent or labels
do not match; (3) principled falsification with adequate information; or (4)
implementation_contract, where the executed analysis used the wrong data, unit,
outcome, or prespecified definition. Mutation repairs that structural failure,
not significance. Preserve the observed data source and set
preserve_data_source=true. If the question can be answered as support,
non-support, or inability to determine, pass it.

IDEA AND FROZEN CONTRACT:
{{COMPACT_IDEA_AND_CONTRACT_JSON}}

COMPLETED STAGE 1-4 ANALYSIS RECORD:
{{BOUNDED_FULL_RUN_EVIDENCE_JSON}}
\end{promptbox}

A justified mutation returns a sparse patch.  The parent remains authoritative
for omitted fields, nested contract changes are recursively merged, the dataset
and real-data policy remain fixed, and tool-plan changes require support from the
reflection and registered tool catalog.

\subsection{P5: analysis code and scientific reflection}

All code-generation responses contain a short natural-language plan followed by
exactly one complete executable Python block.  Stage~1 receives:

\begin{promptbox}{P5-A \quad Stage 1 core-analysis prompt}
You are implementing the small core-analysis module for a publishable real-data
study. Stage 1A has already frozen schema, provenance, and identifier
normalization. Implement only cohort construction, the hypothesis-specific
primary feature/exposure, the primary estimand, and its minimum model diagnostic.
Later modules own resampling, falsification, sensitivity analysis, independent
validation, and plots.

Research idea: {{RESEARCH_CONTRACT_AND_PROPOSAL}}
Memory: {{LONG_AND_SHORT_TERM_MEMORY}}
Instructions:
- This core module must be narrow and executable.
- Do not redo Stage 1A schema discovery or identifier normalization.
- {{REAL_DATA_LOADING_INSTRUCTION}}
- Use stable analysis-runtime helpers and write the experiment index.
Evaluation Metric(s): {{METRICS}}
Implementation guideline: {{COMMON_IMPLEMENTATION_GUIDELINE}}
Installed Packages: {{SHUFFLED_PACKAGE_LIST}}
Data Overview: {{OPTIONAL_DATA_PREVIEW}}
\end{promptbox}

Stages~2--4 receive the following artifact boundary:

\begin{promptbox}{P5-B \quad Stages 2--4 artifact boundary}
Implement Stage {{STAGE_NUMBER}} ({{STAGE_NAME}}) as one small executable module.
The upstream experiment is frozen. Read its saved artifacts through
load_analysis_inputs([...]) and add only this stage's evidence; never copy or
rerun the complete upstream program.

Implement only: {{MODULE_RESPONSIBILITY}}
Use upstream analysis-unit records as immutable inputs; do not read canonical
source tables in this module. Use only resampling and permutation counts in the
binding contract. Keep permutation controls separate from patient/donor
resampling and preserve the true unit of inference. Save every raw record
assigned to this module and write the module's artifact index. Do not silently
replace an infeasible contracted analysis with a weaker proxy.
\end{promptbox}

Generated code is pre-reviewed for execution readiness, registered artifact
access, mandatory outputs, stage-scope compliance, observed-data use, and plain
alignment to the contracted question, groups, and unit.  The frozen contract
supplies the estimand, formula, statistical test, threshold, normalization,
covariate strategy, and biological interpretation.

Execution-result review marks a bug only for a runtime exception, missing
mandatory output, or unparsable result.  Null, negative, underpowered, unstable,
or hypothesis-falsifying findings are valid outputs.  The subsequent in-loop
reflection follows this audit protocol:

\begin{promptbox}{P5-C \quad In-loop scientific audit}
DATA DESIGN: reconstruct included/excluded labels and actual group counts; check
imbalance, unit of inference, independence/pseudoreplication, zero-contribution
resamples, data provenance, exposure/offsets, and required covariates.
METRIC SEMANTICS: write down the implemented numerator, denominator, aggregation
levels, and threshold sequence. Distinguish an individual resampling score from
the fraction of selected items passing a threshold.
STATISTICAL VALIDITY: compare full-data and resampling decision rules, including
multiple-testing correction, effect threshold and direction; check assumptions,
convergence, uncertainty, imbalance, and whether valid resamples change data.
FALSIFICATION: verify from code and artifacts which required permutation/null
tests, negative controls, baselines, sensitivity analyses and distinct seeds ran.
CONTRACT: compare implementation and saved records with the Research Contract.
SCIENTIFIC REFLECTION IS ADVISORY: biological interpretation, assumptions,
limitations and future work are advisory.
BLOCKING ANOMALIES ARE NARROW: only runtime failure, missing mandatory output,
unparsable/non-finite result, synthetic-data substitution, or mutation of the
binding primary estimand/cohort/endpoint can block execution.
\end{promptbox}

For real-data nodes, best-implementation selection prioritizes contract
compliance, complete recomputable artifacts, numerical stability, and a focused
implementation.  Effect magnitude, significance, direction, and anticipated
publishability are outside the selection criterion.

\subsection{P6: memory, summaries, and plotting}

Long-term memory preserves concrete evidence, failed approaches, validity
concerns, and required next actions while merging repetitions within a fixed
character budget.  Final plotting uses this fixed boundary:

\begin{promptbox}{P6 \quad Final plotting boundary}
FINAL REAL-DATA PLOTTING STEP:
All analysis modules have finished. Do not fit models, resample, or recompute
statistics. Read working/artifact_catalog.json first. It is the canonical
dict-shaped catalog. Prefer load_analysis_inputs([...]) and use exact saved
CSV/JSON/NPY/NPZ values. Create only 3-5 paper-relevant figures. Prefer
patient-level estimates, confidence/stability summaries, falsification results,
and sensitivity comparisons actually supported by artifacts. Do not invent
values and do not add training curves unless genuine training records exist.
Save PNG files directly in working/ and close every figure.
\end{promptbox}

Plotting guidelines require a white background, high-contrast text, colorblind-
safe colors, explicit axes and units, sample size and uncertainty where
supported, catalogued artifacts, unconnected unordered categories, 300 dpi,
unclipped legends, and unique descriptive filenames.  The final aggregator is
limited to 12 figures and three panels per figure, with every plotted array and
value traced to an experiment summary.

\subsection{P7: citations and manuscript writing}

Citation gathering uses only Semantic Scholar search results, rejects duplicates,
and records why and where each selected paper is needed.  The writing stages
share this system skeleton:

\begin{promptbox}{P7 \quad Manuscript-writing system skeleton}
{{STAGE_ROLE}}
{{VENUE_FORMATTING_RULE}}
The main text, including figures and tables, is limited to {{PAGE_LIMIT}} pages;
references, the impact statement, and appendices are excluded. The venue style
is a formatting requirement, not a preference for any kind of experimental
result. Preserve the document class, venue package, graphicspath, and embedded
references.bib. Use only supplied verified citations and recorded results.
Return the complete LaTeX manuscript in a single fenced latex block, without
placeholders, translations, or editorial checklists in the paper.

{{WRITING_SKILL_TEXT}}
\end{promptbox}

The draft role writes a scientifically accurate paper from completed experiments.
The polish role improves structure and prose while preserving all numerical
values, methods, uncertainty, limitations, and conclusion strength.  The figure
role aligns every panel, table, caption, label, and textual claim to recorded
evidence.  Missing evidence is reported as uncertainty.  Mechanical repair
covers LaTeX, template, and filename errors while preserving scientific meaning.

\subsection{P8: manuscript and figure review}

The default manuscript reviewer is told to be critical and cautious and returns
a structured review with Summary, Strengths, Weaknesses, Originality, Quality,
Clarity, Significance, Questions, Limitations, Ethical Concerns, Soundness,
Presentation, Contribution, Overall, Confidence, and an Accept/Reject Decision.
A reflection pass checks review accuracy and JSON validity while retaining the
substance of the original review unless it contains a clear error.  Multiple
reviews are aggregated by an area-chair prompt that seeks consensus and respects
all reviewers.

Figure VLM review describes only visible content, checks axes, legends, trends,
captions, and text references, and flags missing labels, unsupported conclusions,
or caption mismatch.  Under a page limit it additionally judges whether a figure
is informative, contains subfigures, or belongs in the appendix.  The common
output protocol is:

\begin{promptbox}{P8 \quad Structured review output}
THOUGHT:
<THOUGHT>

REVIEW JSON:
```json
<JSON>
```
\end{promptbox}

%% file: cellscientist_main.bbl
\begin{thebibliography}{41}
\providecommand{\natexlab}[1]{#1}
\providecommand{\url}[1]{\texttt{#1}}
\expandafter\ifx\csname urlstyle\endcsname\relax
  \providecommand{\doi}[1]{doi: #1}\else
  \providecommand{\doi}{doi: \begingroup \urlstyle{rm}\Url}\fi

\bibitem[Allen et~al.(2023)Allen, Blosser, Sullivan, Dulac, and Zhuang]{allen2023molecular}
William~E Allen, Timothy~R Blosser, Zuri~A Sullivan, Catherine Dulac, and Xiaowei Zhuang.
\newblock Molecular and spatial signatures of mouse brain aging at single-cell resolution.
\newblock \emph{Cell}, 186\penalty0 (1):\penalty0 194--208, 2023.

\bibitem[Baek et~al.(2025)Baek, Song, and Lee]{baek2025single}
Seungbyn Baek, Kyungwoo Song, and Insuk Lee.
\newblock Single-cell foundation models: bringing artificial intelligence into cell biology.
\newblock \emph{Experimental \& Molecular Medicine}, 57\penalty0 (10):\penalty0 2169--2181, 2025.

\bibitem[Beltagy et~al.(2019)Beltagy, Lo, and Cohan]{beltagy2019scibert}
Iz~Beltagy, Kyle Lo, and Arman Cohan.
\newblock Scibert: A pretrained language model for scientific text.
\newblock In \emph{Proceedings of the 2019 Conference on Empirical Methods in Natural Language Processing and the 9th International Joint Conference on Natural Language Processing}, pages 3615--3620. Association for Computational Linguistics, 2019.
\newblock \doi{10.18653/v1/D19-1371}.

\bibitem[Boiko et~al.(2023)Boiko, MacKnight, Kline, and Gomes]{boiko2023coscientist}
Daniil~A. Boiko, Robert MacKnight, Ben Kline, and Gabe Gomes.
\newblock Autonomous chemical research with large language models.
\newblock \emph{Nature}, 624:\penalty0 570--578, 2023.
\newblock \doi{10.1038/s41586-023-06792-0}.

\bibitem[Bran et~al.(2024)Bran, Cox, Schilter, Baldassari, White, and Schwaller]{bran2024chemcrow}
Andres~M. Bran, Sam Cox, Oliver Schilter, Carlo Baldassari, Andrew~D. White, and Philippe Schwaller.
\newblock Augmenting large language models with chemistry tools.
\newblock \emph{Nature Machine Intelligence}, 6:\penalty0 525--535, 2024.
\newblock \doi{10.1038/s42256-024-00832-8}.

\bibitem[Chen and Zou(2025)]{chen2025simple}
Yiqun Chen and James Zou.
\newblock Simple and effective embedding model for single-cell biology built from chatgpt.
\newblock \emph{Nature biomedical engineering}, 9\penalty0 (4):\penalty0 483--493, 2025.

\bibitem[Cui et~al.(2024)Cui, Wang, Maan, Pang, Luo, Duan, and Wang]{cui2024scgpt}
Haotian Cui, Chloe Wang, Hassaan Maan, Kuan Pang, Fengning Luo, Nan Duan, and Bo~Wang.
\newblock scgpt: Toward building a foundation model for single-cell multi-omics using generative ai.
\newblock \emph{Nature Methods}, 21:\penalty0 1470--1480, 2024.
\newblock \doi{10.1038/s41592-024-02201-0}.

\bibitem[Cui et~al.(2025)Cui, Tejada-Lapuerta, Brbi{\'c}, Saez-Rodriguez, Cristea, Goodarzi, Lotfollahi, Theis, and Wang]{cui2025towards}
Haotian Cui, Alejandro Tejada-Lapuerta, Maria Brbi{\'c}, Julio Saez-Rodriguez, Simona Cristea, Hani Goodarzi, Mohammad Lotfollahi, Fabian~J Theis, and Bo~Wang.
\newblock Towards multimodal foundation models in molecular cell biology.
\newblock \emph{Nature}, 640\penalty0 (8059):\penalty0 623--633, 2025.

\bibitem[Ghareeb et~al.(2026)Ghareeb, Chang, Mitchener, Yiu, Szostkiewicz, Shved, Gyimesi, Laurent, Wright, Razzak, White, Finnemann, Hinks, and Rodriques]{ghareeb2026robin}
Ali~E. Ghareeb, Benjamin Chang, Ludovico Mitchener, Angela Yiu, Caralyn~J. Szostkiewicz, Dmytro Shved, Gavin~J. Gyimesi, Jon~M. Laurent, Samantha~M. Wright, Muhammed~T. Razzak, Andrew~D. White, Silvia~C. Finnemann, Michaela~M. Hinks, and Samuel~G. Rodriques.
\newblock A multi-agent system for automating scientific discovery.
\newblock \emph{Nature}, 655:\penalty0 497--505, 2026.
\newblock \doi{10.1038/s41586-026-10652-y}.

\bibitem[Jumper et~al.(2021)Jumper, Evans, Pritzel, Green, Figurnov, Ronneberger, Tunyasuvunakool, Bates, {\v{Z}}{\'\i}dek, Potapenko, et~al.]{jumper2021highly}
John Jumper, Richard Evans, Alexander Pritzel, Tim Green, Michael Figurnov, Olaf Ronneberger, Kathryn Tunyasuvunakool, Russ Bates, Augustin {\v{Z}}{\'\i}dek, Anna Potapenko, et~al.
\newblock Highly accurate protein structure prediction with alphafold.
\newblock \emph{nature}, 596\penalty0 (7873):\penalty0 583--589, 2021.

\bibitem[Kim et~al.(2025)Kim, Lee, Levy~Karin, Kim, Moriwaki, Ovchinnikov, Steinegger, and Mirdita]{kim2025easy}
Gyuri Kim, Sewon Lee, Eli Levy~Karin, Hyunbin Kim, Yoshitaka Moriwaki, Sergey Ovchinnikov, Martin Steinegger, and Milot Mirdita.
\newblock Easy and accurate protein structure prediction using colabfold.
\newblock \emph{Nature Protocols}, 20\penalty0 (3):\penalty0 620--642, 2025.

\bibitem[L{\'a}la et~al.(2023)L{\'a}la, O'Donoghue, Shtedritski, Cox, Rodriques, and White]{lala2023paperqa}
Jakub L{\'a}la, Odhran O'Donoghue, Aleksandar Shtedritski, Sam Cox, Samuel~G. Rodriques, and Andrew~D. White.
\newblock Paperqa: Retrieval-augmented generative agent for scientific research.
\newblock \emph{arXiv preprint arXiv:2312.07559}, 2023.

\bibitem[Lan et~al.(2026)Lan, Kochersberger, Raichur, Szady, Tran, Simeonova, Helmuth, Minagar, Orozco~Fuentes, Kumar, et~al.]{lan2026aging}
Tammy~CT Lan, Alison Kochersberger, Ruth Raichur, Sophia Szady, Hien Tran, Radiana Simeonova, Ashley Helmuth, Andrew Minagar, Maria~Jos{\'e} Orozco~Fuentes, Vipin Kumar, et~al.
\newblock Aging disrupts spatiotemporal coordination in the cycling murine ovary.
\newblock \emph{Nature Aging}, 6\penalty0 (6):\penalty0 1244--1266, 2026.

\bibitem[Lattke et~al.(2026)Lattke, Tan, Sukumaran, Utami, Sintes, Sakthivel, Tan, Lim, Bansal, Rekopoulou, et~al.]{lattke2026single}
Michael Lattke, Wee~Leng Tan, Salil~Kalarikkal Sukumaran, Kagistia~Hana Utami, Marcos Sintes, Srinivasan Sakthivel, Jonathan Tan, Auriel Lim, Vibhavari~Aysha Bansal, Katerina Rekopoulou, et~al.
\newblock Single-cell atlas of the developing down syndrome brain cortex.
\newblock \emph{Nature medicine}, 32\penalty0 (3):\penalty0 1061--1072, 2026.

\bibitem[Lee et~al.(2026)Lee, Jeong, Hong, Choi, Kim, Lee, Choi, Kim, Do, Lee, et~al.]{lee2026defining}
Jusung Lee, Ji~Yun Jeong, Mi~Jeong Hong, Yoon~Ha Choi, Ju~Young Kim, Jang~Hyuck Lee, Jin~Eun Choi, Moonsik Kim, Young~Woo Do, Eung~Bae Lee, et~al.
\newblock Defining the cellular and molecular identities of histologic subtypes in lung adenocarcinoma.
\newblock \emph{Experimental Hematology \& Oncology}, 15\penalty0 (1):\penalty0 12, 2026.

\bibitem[Lewis et~al.(2020)Lewis, Perez, Piktus, Petroni, Karpukhin, Goyal, Kuttler, Lewis, Yih, Rockt{\"a}schel, Riedel, and Kiela]{lewis2020rag}
Patrick Lewis, Ethan Perez, Aleksandra Piktus, Fabio Petroni, Vladimir Karpukhin, Naman Goyal, Heinrich Kuttler, Mike Lewis, Wen-tau Yih, Tim Rockt{\"a}schel, Sebastian Riedel, and Douwe Kiela.
\newblock Retrieval-augmented generation for knowledge-intensive nlp tasks.
\newblock In \emph{Advances in Neural Information Processing Systems}, volume~33, pages 9459--9474, 2020.

\bibitem[Li et~al.(2026)Li, Kundu, Cheng, Gu, Worssam, Jackson, Zhao, Nguyen, Yu, Monteiro, et~al.]{li2026vascular}
Daniel~Y Li, Soumya Kundu, Paul Cheng, Wenduo Gu, Matthew~D Worssam, William~R Jackson, Quanyi Zhao, Trieu Nguyen, Amelia~M Yu, Jo{\~a}o~P Monteiro, et~al.
\newblock Vascular smooth muscle cell state trajectories mediate molecular mechanisms of coronary disease risk.
\newblock \emph{Nature Communications}, 17\penalty0 (1):\penalty0 4059, 2026.

\bibitem[Liu et~al.(2024)Liu, Tong, Yuan, Lin, Luo, Wang, Lu, and Zhang]{liu2024evolution}
Fei Liu, Xialiang Tong, Mingxuan Yuan, Xi~Lin, Fu~Luo, Zhenkun Wang, Zhichao Lu, and Qingfu Zhang.
\newblock Evolution of heuristics: Towards efficient automatic algorithm design using large language model.
\newblock \emph{arXiv preprint arXiv:2401.02051}, 2024.

\bibitem[Lu et~al.(2026)Lu, Lu, Lange, Yamada, Hu, Foerster, Ha, and Clune]{lu2026towards}
Chris Lu, Cong Lu, Robert~Tjarko Lange, Yutaro Yamada, Shengran Hu, Jakob Foerster, David Ha, and Jeff Clune.
\newblock Towards end-to-end automation of ai research.
\newblock \emph{Nature}, 651\penalty0 (8107):\penalty0 914--919, 2026.

\bibitem[Madaan et~al.(2023)Madaan, Tandon, Gupta, Hallinan, Gao, Wiegreffe, Alon, Dziri, Prabhumoye, Yang, Gupta, Majumder, Hermann, Welleck, Yazdanbakhsh, and Clark]{madaan2023selfrefine}
Aman Madaan, Niket Tandon, Prakhar Gupta, Skyler Hallinan, Luyu Gao, Sarah Wiegreffe, Uri Alon, Nouha Dziri, Shrimai Prabhumoye, Yiming Yang, Shashank Gupta, Bodhisattwa~Prasad Majumder, Katherine Hermann, Sean Welleck, Amir Yazdanbakhsh, and Peter Clark.
\newblock Self-refine: Iterative refinement with self-feedback.
\newblock In \emph{Advances in Neural Information Processing Systems}, volume~36, 2023.

\bibitem[Marshall et~al.(2022)Marshall, Noel, Wang, Chen, Murray, Subramanian, Vernon, Bazua-Valenti, Liguori, Keller, et~al.]{marshall2022high}
Jamie~L Marshall, Teia Noel, Qingbo~S Wang, Haiqi Chen, Evan Murray, Ayshwarya Subramanian, Katherine~A Vernon, Silvana Bazua-Valenti, Katie Liguori, Keith Keller, et~al.
\newblock High-resolution slide-seqv2 spatial transcriptomics enables discovery of disease-specific cell neighborhoods and pathways.
\newblock \emph{Iscience}, 25\penalty0 (4), 2022.

\bibitem[Merchant et~al.(2023)Merchant, Batzner, Schoenholz, Aykol, Cheon, and Cubuk]{merchant2023scaling}
Amil Merchant, Simon Batzner, Samuel~S Schoenholz, Muratahan Aykol, Gowoon Cheon, and Ekin~Dogus Cubuk.
\newblock Scaling deep learning for materials discovery.
\newblock \emph{Nature}, 624\penalty0 (7990):\penalty0 80--85, 2023.

\bibitem[Muto et~al.(2021)Muto, Wilson, Ledru, Wu, Dimke, Waikar, and Humphreys]{muto2021single}
Yoshiharu Muto, Parker~C Wilson, Nicolas Ledru, Haojia Wu, Henrik Dimke, Sushrut~S Waikar, and Benjamin~D Humphreys.
\newblock Single cell transcriptional and chromatin accessibility profiling redefine cellular heterogeneity in the adult human kidney.
\newblock \emph{Nature communications}, 12\penalty0 (1):\penalty0 2190, 2021.

\bibitem[Niethamer et~al.(2025)Niethamer, Planer, Morley, Babu, Zhao, Basil, Cantu, Frank, Diamond, Nottingham, et~al.]{niethamer2025longitudinal}
Terren~K Niethamer, Joseph~D Planer, Michael~P Morley, Apoorva Babu, Gan Zhao, Maria~C Basil, Edward Cantu, David~B Frank, Joshua~M Diamond, Ana~N Nottingham, et~al.
\newblock Longitudinal single-cell profiles of lung regeneration after viral infection reveal persistent injury-associated cell states.
\newblock \emph{Cell Stem Cell}, 32\penalty0 (2):\penalty0 302--321, 2025.

\bibitem[Novikov et~al.(2025)Novikov, V{\~u}, Eisenberger, Dupont, Huang, Wagner, Shirobokov, Kozlovskii, Ruiz, Mehrabian, et~al.]{novikov2025alphaevolve}
Alexander Novikov, Ng{\^a}n V{\~u}, Marvin Eisenberger, Emilien Dupont, Po-Sen Huang, Adam~Zsolt Wagner, Sergey Shirobokov, Borislav Kozlovskii, Francisco~JR Ruiz, Abbas Mehrabian, et~al.
\newblock Alphaevolve: A coding agent for scientific and algorithmic discovery.
\newblock \emph{arXiv preprint arXiv:2506.13131}, 2025.

\bibitem[Perez et~al.(2022)Perez, Gordon, Subramaniam, Kim, Hartoularos, Targ, Sun, Ogorodnikov, Bueno, Lu, et~al.]{perez2022single}
Richard~K Perez, M~Grace Gordon, Meena Subramaniam, Min~Cheol Kim, George~C Hartoularos, Sasha Targ, Yang Sun, Anton Ogorodnikov, Raymund Bueno, Andrew Lu, et~al.
\newblock Single-cell rna-seq reveals cell type--specific molecular and genetic associations to lupus.
\newblock \emph{Science}, 376\penalty0 (6589):\penalty0 eabf1970, 2022.

\bibitem[Qiu et~al.(2024)Qiu, Martin, Welsh, Daza, Le, Huang, Nichols, Taylor, Fulton, O’Day, et~al.]{qiu2024single}
Chengxiang Qiu, Beth~K Martin, Ian~C Welsh, Riza~M Daza, Truc-Mai Le, Xingfan Huang, Eva~K Nichols, Megan~L Taylor, Olivia Fulton, Diana~R O’Day, et~al.
\newblock A single-cell time-lapse of mouse prenatal development from gastrula to birth.
\newblock \emph{Nature}, 626\penalty0 (8001):\penalty0 1084--1093, 2024.

\bibitem[Roberts et~al.(2026)Roberts, Abrams, Cappelletti, Moqri, Heugel, Caufield, Bourdenx, Li, Banerjee, Foschini, et~al.]{roberts2026openscientist}
Kaleigh~F Roberts, Zachary~B Abrams, Luca Cappelletti, Mahdi Moqri, Nicholas Heugel, J~Harry Caufield, Mathieu Bourdenx, Yan Li, Jineta Banerjee, Luca Foschini, et~al.
\newblock Openscientist: evaluating an open agentic ai co-scientist to accelerate biomedical discovery.
\newblock \emph{medRxiv}, 2026.

\bibitem[Romera-Paredes et~al.(2024)Romera-Paredes, Barekatain, Novikov, Balog, Kumar, Dupont, Ruiz, Ellenberg, Wang, Fawzi, et~al.]{romera2024mathematical}
Bernardino Romera-Paredes, Mohammadamin Barekatain, Alexander Novikov, Matej Balog, M~Pawan Kumar, Emilien Dupont, Francisco~JR Ruiz, Jordan~S Ellenberg, Pengming Wang, Omar Fawzi, et~al.
\newblock Mathematical discoveries from program search with large language models.
\newblock \emph{Nature}, 625\penalty0 (7995):\penalty0 468--475, 2024.

\bibitem[Shinn et~al.(2023)Shinn, Cassano, Gopinath, Narasimhan, and Yao]{shinn2023reflexion}
Noah Shinn, Federico Cassano, Ashwin Gopinath, Karthik Narasimhan, and Shunyu Yao.
\newblock Reflexion: Language agents with verbal reinforcement learning.
\newblock In \emph{Advances in Neural Information Processing Systems}, volume~36, 2023.

\bibitem[Takeuchi et~al.(2026)Takeuchi, Yasumizu, Morita, Ishikawa, Ogawa, Motooka, Okuzaki, Nagata, Ishihara, Miyashita, et~al.]{takeuchi2026single}
Eriko Takeuchi, Yoshiaki Yasumizu, Junko Morita, Masakazu Ishikawa, Kotaro Ogawa, Daisuke Motooka, Daisuke Okuzaki, Miho Nagata, Yasuki Ishihara, Yohei Miyashita, et~al.
\newblock Single-nucleus multiome shows motor neuron glutamate overactivation in amyotrophic lateral sclerosis.
\newblock \emph{Brain}, 149\penalty0 (7):\penalty0 2480--2494, 2026.

\bibitem[Theodoris et~al.(2023)Theodoris, Xiao, Chopra, Chaffin, Al~Sayed, Hill, Mantineo, Brydon, Zeng, Liu, and Ellinor]{theodoris2023geneformer}
Christina~V. Theodoris, Ling Xiao, Anant Chopra, Mark Chaffin, Zeina~R. Al~Sayed, Matthew~C. Hill, Helene Mantineo, Elizabeth Brydon, Zexian Zeng, X.~Shirley Liu, and Patrick~T. Ellinor.
\newblock Transfer learning enables predictions in network biology.
\newblock \emph{Nature}, 618:\penalty0 616--624, 2023.
\newblock \doi{10.1038/s41586-023-06139-9}.

\bibitem[Yamada et~al.(2025)Yamada, Lange, Lu, Hu, Lu, Foerster, Clune, and Ha]{yamada2025ai}
Yutaro Yamada, Robert~Tjarko Lange, Cong Lu, Shengran Hu, Chris Lu, Jakob Foerster, Jeff Clune, and David Ha.
\newblock The ai scientist-v2: Workshop-level automated scientific discovery via agentic tree search.
\newblock \emph{arXiv preprint arXiv:2504.08066}, 2025.

\bibitem[Yan et~al.(2026)Yan, Lin, Kumar, Bai, Thennavan, Li, Sei, Tran, Hu, Rao, et~al.]{yan2026ecotypes}
Yun Yan, Yiyun Lin, Tapsi Kumar, Shanshan Bai, Aatish Thennavan, Jianzhuo Li, Emi Sei, Tuan Tran, Min Hu, Mitchell Rao, et~al.
\newblock Ecotypes of triple-negative breast cancer in response to chemotherapy.
\newblock \emph{Nature}, pages 1--10, 2026.

\bibitem[Yao et~al.(2023{\natexlab{a}})Yao, Yu, Zhao, Shafran, Griffiths, Cao, and Narasimhan]{yao2023tot}
Shunyu Yao, Dian Yu, Jeffrey Zhao, Izhak Shafran, Thomas~L. Griffiths, Yuan Cao, and Karthik Narasimhan.
\newblock Tree of thoughts: Deliberate problem solving with large language models.
\newblock In \emph{Advances in Neural Information Processing Systems}, volume~36, pages 11809--11822, 2023{\natexlab{a}}.

\bibitem[Yao et~al.(2023{\natexlab{b}})Yao, Zhao, Yu, Du, Shafran, Narasimhan, and Cao]{yao2023react}
Shunyu Yao, Jeffrey Zhao, Dian Yu, Nan Du, Izhak Shafran, Karthik~R. Narasimhan, and Yuan Cao.
\newblock React: Synergizing reasoning and acting in language models.
\newblock In \emph{International Conference on Learning Representations}, 2023{\natexlab{b}}.

\bibitem[Yao et~al.(2025)Yao, Liu, Lin, Lu, Wang, and Zhang]{yao2025multi}
Shunyu Yao, Fei Liu, Xi~Lin, Zhichao Lu, Zhenkun Wang, and Qingfu Zhang.
\newblock Multi-objective evolution of heuristic using large language model.
\newblock In \emph{Proceedings of the AAAI Conference on Artificial Intelligence}, volume~39, pages 27144--27152, 2025.

\bibitem[Ye et~al.(2024)Ye, Wang, Cao, Berto, Hua, Kim, Park, and Song]{ye2024reevo}
Haoran Ye, Jiarui Wang, Zhiguang Cao, Federico Berto, Chuanbo Hua, Haeyeon Kim, Jinkyoo Park, and Guojie Song.
\newblock Reevo: Large language models as hyper-heuristics with reflective evolution.
\newblock \emph{Advances in neural information processing systems}, 37:\penalty0 43571--43608, 2024.

\bibitem[Zhang et~al.(2026)Zhang, Liu, Zhu, Wu, Wang, Zhou, Zheng, Wang, Wu, and Heng]{zhang2026cellverse}
Fan Zhang, Tianyu Liu, Zhihong Zhu, Hao Wu, Haixin Wang, Donghao Zhou, Yefeng Zheng, Kun Wang, Xian Wu, and Pheng-Ann Heng.
\newblock Cellverse: Do large language models really understand cell biology?
\newblock \emph{Advances in Neural Information Processing Systems}, 38, 2026.

\bibitem[Zhang et~al.(2024)Zhang, Chen, Jin, Wang, Ji, Wang, and Han]{zhang2024scientificllmsurvey}
Yu~Zhang, Xiusi Chen, Bowen Jin, Sheng Wang, Shuiwang Ji, Wei Wang, and Jiawei Han.
\newblock A comprehensive survey of scientific large language models and their applications in scientific discovery.
\newblock In \emph{Proceedings of the 2024 Conference on Empirical Methods in Natural Language Processing}, pages 8783--8817. Association for Computational Linguistics, 2024.
\newblock \doi{10.18653/v1/2024.emnlp-main.498}.

\bibitem[Zheng et~al.(2017)Zheng, Terry, Belgrader, Ryvkin, Bent, Wilson, Ziraldo, Wheeler, McDermott, Zhu, et~al.]{zheng2017massively}
Grace~XY Zheng, Jessica~M Terry, Phillip Belgrader, Paul Ryvkin, Zachary~W Bent, Ryan Wilson, Solongo~B Ziraldo, Tobias~D Wheeler, Geoff~P McDermott, Junjie Zhu, et~al.
\newblock Massively parallel digital transcriptional profiling of single cells.
\newblock \emph{Nature communications}, 8\penalty0 (1):\penalty0 14049, 2017.

\end{thebibliography}
